\documentclass[twocolumn,trackchanges]{aastex7}

\usepackage{CJK}

\newcommand{\petit}{\texttt{petitRADTRANS}}

\newcommand{\teff}{T$_{\rm eff}$}

\newcommand{\kms}{$\rm km\,s^{-1}$}
\newcommand{\kpvsys}{$K_{\rm p} - \Delta v_{\rm sys}$}
\newcommand{\kp}{$K_{\rm p}$}
\newcommand{\vsys}{$\Delta v_{\rm sys}$}
\newcommand{\ktb}{KELT-20~b}
\newcommand{\wtb}{WASP-33~b}

\newcommand{\knb}{KELT-9~b}

\newcommand{\ucla}{Department of Physics \& Astronomy, 430 Portola Plaza, University of California, Los Angeles, CA 90095, USA}

\newcommand{\umich}{Department of Astronomy, University of Michigan, 1085 S. University Ave., Ann Arbor, MI 48109,
USA}

\received{\today}

\shorttitle{3D chemistry in KELT-20 b}
\shortauthors{Finnerty et al.}
\graphicspath{{./}{}}

\begin{document}
\begin{CJK*}{UTF8}{gbsn}

\title{Exploring chemical inhomogeneities in the atmosphere of KELT-20 b with high-resolution spectroscopy}

\correspondingauthor{Luke Finnerty}
\email[show]{lfinnert@umich.edu}

\author[0000-0002-1392-0768]{Luke Finnerty}
\affiliation{\umich}
\email{lfinnert@umich.edu}

\author[0000-0003-3963-9672]{Emily Rauscher}
\affiliation{\umich}
\email{erausche@umich.edu}




\author[0000-0002-0176-8973]{Michael P. Fitzgerald}
\affiliation{\ucla}
\email{mpfitz@ucle.edu}

\author[0000-0002-5099-8185]{Marshall C. Johnson}
\affiliation{Department of Astronomy, The Ohio State University, 100 W 18th Ave, Columbus, OH 43210 USA}
\email{johnson.7240@osu.edu}

\author[0000-0002-4361-8885]{Ji Wang (王吉)}
\affiliation{Department of Astronomy, The Ohio State University, 100 W 18th Ave, Columbus, OH 43210 USA}
\email{wj198414@gmail.com}

\begin{abstract}

Ultra-hot Jupiters (UHJs) are the hottest known exoplanets, with dayside temperatures approaching those of K-type stars. These extreme temperatures lead to dayside dissociation of molecules and ionization of transition metals, resulting in significant changes in the expected composition with longitude if thermochemical equilibrium is assumed. The dissociation of H$_2$O to OH on the dayside of UHJs is a particularly important example of this, as assumptions about dissociation will strongly impact inferences for C/O ratio and bulk composition. Previous works have reported kinematic offsets between H$_2$O, OH, and CO signals in ground-based high-resolution spectroscopy, providing evidence that these species have different spatial distributions in UHJ atmospheres. In this work, we present a joint analysis of pre- and post-eclipse $K$ band observations of the UHJ \ktb\ obtained with Keck II/KPIC. We examine the frame-by-frame detection of CO and H$_2$O to assess changes in the relative strength of the corresponding molecular features with phase. We find that the KPIC observations lack the required signal-to-noise to quantify differing spatial distributions of H$_2$O and CO, but simulations at sensitivities achievable with ELTs suggest future observatories will be able to easily measure the resulting spectral changes. ELT observations will therefore require analysis tools which can account for time-dependent changes in reference frame and relative strength of individual species. 

\end{abstract}


\section{Introduction} \label{sec:intro}

\begin{deluxetable}{ccc}
    \tablehead{\colhead{Property} & \colhead{Value} & \colhead{Ref.}}
    \startdata
        & \textbf{KELT-20} & \\
        \hline
        RA & 19:38:38.7 &  \citet{gaiaedr3} \\
        Dec & +31:13:09 &  \citet{gaiaedr3} \\
        Sp. Type & A2V & \citet{lund2017} \\
        $K_{\rm mag}$ & $7.415\pm0.017$ & \citet{cutri2003}  \\
        Mass & $1.76^{+0.14}_{-0.19} M_\odot$ & \citet{lund2017}  \\
        Radius & $1.60\pm0.06 R_\odot$ & \citet{talens2018} \\
        \teff & $8730^{+250}_{-260}$ K & \citet{lund2017}  \\
        $\log g$ & $4.29^{+0.017}_{-0.020}$ [cgs] &  \citet{lund2017} \\
        $v\sin i$ & $114\pm3$ \kms & \citet{talens2018} \\
        $v_{\rm rad}$ & $-23.3\pm0.3$ \kms & \citet{lund2017}  \\
        $\rm [Fe/H]$ & $-0.02\pm0.07$  & \citet{talens2018}   \\
        \smallskip \\
        \hline
         & \textbf{KELT-20 b} & \\
        \hline
        Period &  $3.4741012\pm2\times10^{-7}$ \rm\ days & \citet{exofop3} \\
        $\rm t_{\rm transit}$ & $\rm JD\ 2460337.98638\pm5\times10^{-5}$ & \citet{exofop3}  \\
        $a$ & $0.057\pm0.006$ AU &  \citet{talens2018}  \\
        $i$ & $86.4^{\circ+0.5}_{-0.4}$ & \citet{talens2018}  \\
        $K_{\rm p}$ & $176.7\pm0.6$ \kms & \citet{yan2022}  \\
        Mass & $<3.372\ M_J$ & \citet{lund2017} \\
        Radius & $1.83\pm0.07\ R_J$ & \citet{talens2018} \\
        $\rm T_{\rm eq}$ & $2262\pm73$ K & \citet{talens2018}  \\
    \enddata
    \caption{Stellar and planetary properties for the KELT-20 system.} 
    \label{tab:props}
\end{deluxetable}

Hot Jupiters are generally expected to be tidally synchronized with their host star, with permanent day and night sides. The intense illumination of the dayside leads to high temperatures, and in the case of Ultra-Hot Jupiters (UHJs), having $\rm T_{eq} > 2000\ K$, drives strong thermal inversions and dissociation of H$_2$O, which is seen both observationally \citep[e.g.][]{brogi2023, smith2024, ramkumar2025, finnerty2025k20, finnerty2026uhj}, and in theoretical models \citep[e.g.][]{arcangeli2018, parmentier2018, lothringer2018, kitzmann2018}. In contrast, the models predict UHJ nightsides are significantly cooler, lacking thermal inversions \citep{tan2024}, and potentially with significant cloud cover \citep{komacek2022}, leading to dramatic changes in the observed planetary spectrum with orbital phase and strong infrared phase curve amplitudes \citep[e.g.][]{coulombe2023,mikal-evans2023, frazier2026}, although H$_2$ recombination heating may significantly increase nightside temperatures \citep{bell2018}. 

The difference in physical conditions with longitude on hot Jupiters should lead to chemical heterogeneities between the dayside and nightside hemispheres. Variable transmission signals observed with ground-based high-resolution spectroscopy have been attributed to chemical gradients or condensation \citep{ehrenreich2020, wardenier2021, kesseli2022}, but similar signals can also be produced by clouds \citep{savel2022}, or by wind and temperature structures shaped by magnetic drag \citep{beltz2023}. Subsequent simulations of 3D transmission spectra have found that multiple processes can produce similar apparent asymmetries, making physical interpretation of these measurements challenging \citep{savel2023}. 

Measuring atomic and molecular abundances can provide an indirect probe of global circulation and chemical processes. Titanium in particular has emerged as a potential tracer of nightside condensation and cold trapping. Dayside titanium depletion compared to other transition metals has been reported for the UHJ WASP-121~b and interpreted as evidence for a nightside colt trap \citep{hoeijmakers2020, merritt2021,  hoeijmakers2024}, with similar results also reported for the UHJs WASP-76~b \citep{pelletier2023} and WASP-189~b \citep{pelletier2026}. \citet{gandhi2023} found underabundances of Ti, TiO, Ca, and Na across a six-object UHJ survey, suggesting the depletion process is ubiquitous within this population, which has been supported by recent population-level studies \citep{prinoth2022}. \citet{pelletier2026rev} provides a review of the current state of observational characterization of UHJs.

At cooler temperatures, infrared emission observations of the hot Jupiter NGTS-10A~b with \textit{JWST} have revealed the dominant carbon species on the nightside of the planet to be CO, despite temperatures low enough that CH$_4$ would be expected under local chemical equilibrium, suggesting that a global day-to-night wind is moving material from the dayside hemisphere faster than the chemical timescale \citep{parmentier2026}. A similar lack of nightside methane despite expectations of its presence under chemical equilibrium was previously reported for WASP-43~b \citep{bell2024}. These results suggest disequilibrium chemistry is ubiquitous on the nightsides of hot Jupiters.

Compared with transmission spectroscopy, emission observations have access to a wider range of planetary phases, including the nightside hemisphere and, for inclined planets, the polar regions. High-resolution emission spectroscopy is a particularly promising avenue for characterizing chemical inhomogeneities, as species can be uniquely identified and kinematic offsets of a few \kms\ due to circulation patterns can be confidently measured. Offsets of $1-2$ \kms\ between CO, H$_2$O, and OH have been reported for multiple UHJs, including WASP-18~b \citep{brogi2023} and WASP-121~b \citep{smith2024}.  These offsets are expected to be a general feature of UHJ atmospheres \citep{beltz2022} due to dissociation of H$_2$O in the hottest regions of the planet, leading to different distributions of chemical species across the line-of-sight velocity structure of the planet disk \citep{wardenier2023}. The velocity offsets may bias abundances if retrieval pipelines assume a consistent reference frame for all species. Emission spectroscopy can also be used to constrain changes in the overall strengths of planetary emission lines, measuring the change in the observed thermal gradient with longitude \citep{pino2022, vansluijs2023, zhang2026, kesseli2026}.

Dissociation of H$_2$O in UHJs provides an ideal situation to develop and test techniques to characterize phase-dependent chemistry. Observationally, evidence for H$_2$O dissociation is common in UHJs \citep[e.g.][]{gandhi2020w18, brogi2023, bazinet2025, finnerty2025k20}. The dissociation is well described semi-analytically \citep{parmentier2018}, and the dissociation product OH is also detectable in the near-infrared \citep[e.g.][]{nugroho2021}. Most importantly, significant H$_2$O features are present in the $K$ band near the 2.3\micron\ CO band. The CO triple bond is extremely stable, and as a result CO does not significantly dissociate even under UHJ conditions. The resulting spatially homogeneous CO abundance provides a stable tracer to compare to other species \citep{savel2023}. 

Previously, we reported $K$-band emission observations of 6 UHJs with Keck/KPIC \citep{finnerty2026uhj}. Those observations consisted of only a single pre- or post-eclipse epoch for each target, and the limited phase coverage precluded exploration of 3D effects. In this work, we combine the post-eclipse \ktb\ observations reported in \citet{finnerty2025k20} with additional pre-eclipse observations from KPIC to explore possible phase-dependence in H$_2$O or OH features. We also perform a series of simulations to assess what kinds of chemical inhomogeneities would be detectable with current and planned instruments. Section \ref{sec:obsmethods} describes the observations and retrieval setup. Results from the retrieval analysis are presented in Section \ref{sec:res}, and the time series analysis is presented in Section \ref{sec:time}. We discuss the implications for 3D characterization of UHJs in Section \ref{sec:disc}. Section \ref{sec:conc} concludes.  

\section{Observations and methods}\label{sec:obsmethods}

\subsection{Observations}\label{sec:obs}

\begin{figure*}
    \centering
    \includegraphics[width=0.95\linewidth]{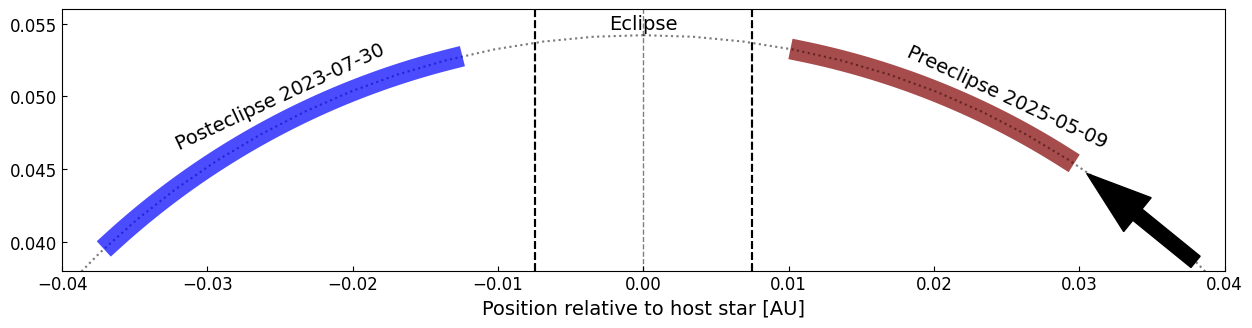}
    \caption{Phase coverage of the \ktb\ observations. Preeclipse phases are shown in red on the right, and posteclipse in blue on the left. The arrow indicates the direction of orbital motion of \ktb. The vertical dashed lines indicate the range of the secondary eclipse. The posteclipse observations cover a slightly wider phase range, and are slightly further from the secondary eclipse.}
    \label{fig:phase}
\end{figure*}

Figure \ref{fig:phase} illustrates the orbital phase coverage of the observations presented. Observations were obtained with Keck II/KPIC \citep{kpic, echeverri2022, kpicII}, which provided a diffraction-limited feed to the Keck II/NIRSPEC \citep{nirspec, nirspecupgrade, nirspecupgrade2} high-resolution spectrograph in the infrared $H$, $K$, and $L$ bands until its decommissioning at the end of 2025. KPIC was designed for the characterization of directly imaged planets, such as the HR~8799 system \citep{wang2021}, and used single-mode fibers to minimize the sky background and reduce coupling of starlight speckles into the spectrograph \citep[see][for a brief description]{mawet2021}. The improved stability offered by the fiber feed was also beneficial for characterizing hot Jupiters through HRCCS techniques \citep{finnerty2023}, and the background rejection capability enabled $L$-band HRCCS \citep{finnerty2025hd209}. While the original design of KPIC intended for the four science fibers to enable simultaneous measurement and subtraction of background, in practice the measured sky background levels were extremely low, and each fiber had slight differences in line-spread and wavelength solutions, complicating such a subtraction. Background subtraction was instead performed using afternoon calibrations or A-B subtraction when nodding between multiple fibers. 

The observations presented here were obtained in the $K$ band, and have an approximate resolving power $R = \lambda/\Delta\lambda\sim35,000$, corresponding to a $\sim9$ \kms\ FWHM for the resolution element. The post-eclipse observations were originally described in \citet{finnerty2025k20}, but we present a summary below for completeness. The post-eclipse observations are presented for the first time in this work. 

\subsection{Posteclipse}

These observations were previously presented in \citet{finnerty2025k20}, and a reanalysis was presented in \citet{finnerty2026uhj}. The observations were obtained on UT 2023 July 30 over approximately 6.5 hours of wall time. A total of 71 exposures were obtained, with a 300 second integration time. The observations were obtained in staring mode on science fiber 4 of KPIC, and background subtraction was performed using calibration frames obtained in the afternoon. The observations covered a phase range of $0.54-0.62$, over which the nominal star-frame radial velocity of \ktb\ changes form $-43$ \kms\ to $-119$ \kms, with a maximum intra-frame velocity change of $1.2$ \kms. 

Conditions were good throughout the observation. Typical throughputs from the top of the atmosphere were in the $3-4\%$ range throughout the observations, slightly better than median performance for KPIC phase II. \ktb\ was observed while rising, beginning at an airmass of 1.72 and ending at 1.25. The average SNR per pixel per frame after flux extraction was approximately 133. HIP~95771 was observed at the end of the science sequence for wavelength calibration. 

\subsection{Preeclipse}

These observations were obtained as part of a followup program to the main KPIC hot Jupiter survey, which aimed to obtain complementary phase coverage on three UHJs observed in the main survey to explore changes in the observed spectrum with orbital phase. Due to poor weather, only \ktb\ was observed successfully. 

The pre-eclipse observations were obtained in the second half of the night on UT 2025 May 09, spanning approximately 5 hours of wall time. A total of 54 frames were obtained, again using a 300 second integration time. Observations were obtained in staring mode on KPIC science fiber 3, which offered the best performance of the four KPIC science fibers that night. The observed phases ranged from $0.41-0.47$, during which time the nominal planetary radial velocity changed from $94$ \kms\ to $35$ \kms. The maximum intra-frame velocity change was again approximately $1.2$ \kms.

Conditions were excellent throughout the observations. At the beginning of the observations, the top of atmosphere throughput was approximately $3.6\%$, and throughput improved significantly as the airmass decreased, sustaining $>4.5\%$ through the last 90 minutes of observations. Observations began at an airmass of 1.9, and concluded at 1.03. The average SNR per pixel per frame after flux extraction was approximately 141. HIP~62944 was observed at the start of the night for wavelength calibration. 

\subsection{Data reduction}

The data reduction followed the same procedure as described in \citet{finnerty2026uhj}, based on a modified version of the KPIC DRP\footnote{\href{https://github.com/kpicteam/kpic_pipeline/}{https://github.com/kpicteam/kpic\_pipeline/}} which accounts for channel-to-channel variations in the trace width for determining optimal extraction \citep{horne1986} weights. We refer the reader to \citet{finnerty2025k20, finnerty2026uhj}, for details on this pipeline. Background subtraction was performed using afternoon calibration frames. The wavelength solutions were obtained by fitting a stellar$\times$ telluric model to the observed wavelength calibration sources, and were checked manually for accuracy. Previous analyses of KPIC hot Jupiter observations have differed on whether to include the bluemost three orders of the KPIC $K$-band mode (37--39, 1.94--2.09$\mu$m), which are significantly impacted by telluric CO$_2$ absorption. While these orders were included in \citet{finnerty2026uhj}, we opt to exclude these orders in this analysis. The planet spectra in these orders show strong H$_2$O and OH features, and airmass-dependent changes in the telluric spectrum in these orders could potentially be confused with the phase-dependent changes in H$_2$O or OH feature strengths which we are attempting to measure. We estimate the uncertainties as described in \citet{finnerty2026uhj}, which is based on the approach described in \citet{Gibson2022}. 

\subsection{Retrieval Setup}\label{sec:ret}

The retrieval framework used for this analysis is the same as described in \citet{finnerty2026uhj}, without significant modification. Here we provide a summary for completeness, with an emphasis on the differences compared to \citet{finnerty2026uhj}. 

\subsubsection{Detrending}

The detrending approach is the same as described in \citet{finnerty2026uhj}. For each order we scale each frame in the time series to a consistent median, then divide the entire time series by the median spectrum. We then perform a principal component analysis (PCA) to remove the remaining telluric residuals and subtract the first six components, which are saved to add to the forward model during the likelihood evaluation \citep{line2021}. \citet{finnerty2026uhj} demonstrated that the final posterior for the post-eclipse data is consistent when omitting 4, 6, or 8 principal components, and we perform our analysis here omitting 6 components, consistent with the fiducial retrievals reported in that work.

\subsubsection{Pressure-temperature and kinematic parameters}

We use a 3-parameter model for the $P-T$ profile based on \citet{guillot2010}, fitting for the log infrared opacity ($\log \kappa$), log infrared/optical opacity ($\log \gamma$), and equilibrium temperature ($\rm T_{equ}$). The \citet{guillot2010} parameterization also includes an internal temperature, which we fix to 100 K. This parameter should not vary significantly with orbital phase, in contrast to the other three $P-T$ parameters, and furthermore only impacts the $P-T$ profile in the lower atmosphere, below the $K$-band photosphere, motivating its omission. In retrievals where the internal temperature is included as a free parameter, it is consistently unconstrained. For the joint retrievals, we fit a separate $P-T$ profile for the pre- and post-eclipse observations, which permits different total and relative strengths of spectral features between epochs even as the molecular abundances are held constant. 

We fit for offsets from the nominal planetary radial velocity semi-amplitude, $\Delta K_p$, and a systemic velocity offset, $\Delta v_{sys}$. When we combined both pre- and post-eclipse datasets into a single analysis, the resulting constraints on these parameters had uncertainties of $\pm0.3$ \kms. This is a significantly smaller uncertainty than the propagated uncertainty of the ephemeris and is smaller than the scale of offsets we expect from global circulation patterns, suggesting that the retrievals were overconstraining the velocity parameters. We therefore included an additional velocity offset between the observation epochs in the joint retrievals. As in \citet{finnerty2025k20, finnerty2026uhj}, we also include a rotational broadening kernel in the retrievals, but do not interpret this parameter physically due to systematic uncertainties in the intrinsic width of the KPIC line-spread function \citep[see][for additional discussion of the KPIC LSF]{Finnerty2022, finnerty2025k20}.

\subsubsection{Abundance profiles and opacities}

The mixing profile treatments in this work are the same as those described in \citet{finnerty2026uhj}, to which we refer the reader for details. In brief, the equilibrium retrievals fit for [C/H], [O/H], and [M/H], using \texttt{easyCHEM} \citep{lei2024} to compute the mixing profiles assuming local chemical equilibrium for the model $P-T$ profile. For the free retrievals, we use the \citet{parmentier2018} parameterization of the H$_2$O mixing profile, a fixed-with-altitude profile for CO and Fe, and the power-law treatment for OH described in \citet{finnerty2026uhj}. We also continue to apply a penalty to high ($>2.8 \rm\ AMU$) mean molecular weights as described in \citet{finnerty2026uhj}. 

For the joint retrievals, we assume the same abundances pre- and post- eclipse. For the equilibrium retrievals, the atomic abundance parameters are intended to be the bulk planetary abundances, while for the free retrievals the species abundances reflect the deep-atmosphere mixing ratios, which are similarly expected to reflect the bulk composition. Differences between features in the pre- and post-eclipse spectra can still arise from changes to the $P-T$ profile. A temperature structure producing stronger/deeper H$_2$O dissociation would increase the ratio of CO features to H$_2$O features, while global shifts in the temperature and/or contrast of the $P-T$ profile will change the global strength of molecular features. This approach is based on the expectation that the bulk composition is globally constant, and changes in the observed spectrum with phase will be due to changes in temperature structure with longitude.

Opacity sources for all species were the same as for \citet{finnerty2026uhj}, but we updated the Fe opacity table to extend to higher temperatures. The OH, $^{12}$CO, and $^{13}$CO opacity tables were previously described in \citet{finnerty2023}. For both CO isotopologues we used the HITEMP 2019 lists \citep{hitemp2020} and the \citet{li2015} partition function. For OH we used the partition function from \citet{YOUSEFI2018} and HITEMP 2020 linelist \citep{hitemp2020}. Opacities for CO and OH were generated via ExoCross \citep{exocross2018} following instructions in the \petit~documentation. For H$_2$O we used the default tables included in \petit\ based on the \citet{polyansky2018} POKAZATEL linelist. The Fe opacity is based on the Kurucz atomic line lists, as is the default \petit\ Fe opacity table, but we used \texttt{pyROX} \citep{pyrox} to extend the temperature grid up to 9000 K. For H$_2$ we used the default \petit\ opacity based on \citet{rothman2013}. We also include CIA opacities for $\rm H_2 - H_2$ \citep{borysow2001, borysow2002} and $\rm H_2-He$ \citep{borysow1988, borysow1989a, borysow1989b}, and used the scattering mode for \petit. 

\subsubsection{Sampling}

Posterior estimation was performed with the \texttt{MultiNest} \citep{feroz2008, feroz2009, buchner2014, feroz2019} implementation of nested sampling \citep{skilling2004}. Sampling was performed using 600 live points and a convergence criteria $\Delta\log z < 0.01$. Log-likelihoods were computed using the \citet{gibson2020} prescription. For the joint retrieval, a separate log-likelihood was computed for the pre- and post-eclipse time series and summed.

\section{Results}\label{sec:res}

\begin{deluxetable*}{cccccc}
    \tablehead{\colhead{Name} & Symbol  & \colhead{Prior} & \colhead{Pre-eclipse} & \colhead{Post-eclipse} & \colhead{Combined}}
    \startdata
        Preeclipse log infrared opacity [$\rm cm^{2} g^{-1}$] & $\log \kappa$  & Uniform($-4,0$)       & $-1.7^{+0.8}_{-0.7}\ (-2.5)$   & -                               &  $-1.0^{+0.4}_{-0.6}\ (-0.9)$ \\
        Preeclipse log infrared/optical opacity& $\log \gamma$                 & Uniform($0,3$)        & $1.2^{+0.5}_{-0.4}\ (1.0)$     & -                               &  $1.9^{+0.4}_{-0.4}\ (2.3)$ \\
        Preeclipse Equilibrium temperature [K] & $\rm T_{equ}$                 & Uniform($1500,5000$)  & $3170^{+680}_{-660}\ (3640)$   & -                               &  $2210^{+430}_{-430}\ (1850)$ \\
        Posteclipse log infrared opacity [$\rm cm^{2} g^{-1}$] & $\log \kappa$ & Uniform($-4,0$)       & -                              & $-1.2^{+0.4}_{-0.5}\ (-0.8)$    &  $-1.3^{+0.5}_{-0.6}\ (-1.3)$ \\
        Posteclipse log infrared/optical opacity & $\log \gamma$               & Uniform($0,3$)        & -                              & $1.6^{+0.3}_{-0.4}\ (1.7)$      &  $1.7^{+0.4}_{-0.4}\ (2.2)$ \\ 
        Posteclipse Equilibrium temperature [K] & $\rm T_{equ}$                & Uniform($1500,5000$)  & -                              & $1870^{+390}_{-250}\ (1790)$    &  $2000^{+470}_{-340}\ (1520)$ \\
        $\Delta K_{\rm p}$  [\kms] & $ K_{\rm p}$                                     & Uniform($-40,40$)     & $-4.2^{+4.6}_{-4.5}\ (-3.8)$   & $-6.7^{+4.1}_{-4.5}\ (-7.4)$    &  $-6.0^{+3.2}_{-3.0}\ (-5.8)$ \\
        $v_{\rm sys}$ offset [\kms] & $\Delta v_{\rm sys}$                     & Uniform($-20,20$)     & $0.9^{+1.6}_{-1.5}\ (0.9)$     & $-4.1^{+1.9}_{-2.1}\ (-4.6)$    &  $1.6^{+1.1}_{-1.2}\ (1.5)$ \\
        Inter-epoch velocity offset [\kms] & $\Delta v_{\rm band}$             & Uniform($-10,10$)     & -                              & -                               &   $-5.4^{+2.6}_{-2.4}\ (-5.2)$ \\
        Rotational velocity [\kms] & $v_{\rm rot}$                             & Uniform($0,15$)       & $1.9^{+1.5}_{-1.2}\ (0.3)$     & $7.5^{+1.1}_{-1.1}\ (7.7)$      &  $5.3^{+1.0}_{-1.2}\ (5.1)$ \\
        Deep H$_2$O abundance & $\log \rm H_2O_{VMR}$                          & Uniform($-12,-0.3$)   & $-4.0^{+1.5}_{-1.5}\ (-5.5)$   & $-2.4^{+0.6}_{-0.8}\ (-1.7)$    &  $-2.5^{+0.6}_{-0.9}\ (-2.1)$ \\
        $^{12}$CO abundance & $\log \rm ^{12}CO_{VMR}$                         & Uniform($-12,-0.3$)   & $-4.2^{+0.9}_{-0.9}\ (-5.5)$   & $-2.6^{+0.4}_{-0.5}\ (-2.2)$    & $-3.0^{+0.4}_{-0.6}\ (-2.7)$ \\
        Max OH abundance & $\log \rm OH_{VMR}$                                 & Uniform($-12,-1$)     & $-7.9^{+2.7}_{-2.6}\ (-8.6)$   & $-6.4^{+3.5}_{-3.6}\ (-1.8)$    &  $-6.4^{+3.1}_{-3.8}\ (-2.4)$ \\
        Fe abundance & $\log \rm Fe$                                           & Uniform($-12,-1$)     & $-8.7^{+2.0}_{-2.1}\ (-8.1)$   & $-7.6^{+3.0}_{-2.9}\ (-10.3)$   &  $-8.2^{+2.4}_{-2.6}\ (-6.1)$ \\
        $^{13}$CO abundance & $\log \rm ^{13}CO_{VMR}$                         & Uniform($-12,-1$)     & $-8.6^{+2.2}_{-2.2}\ (-9.1)$   & $-8.1^{+2.6}_{-2.5}\ (-11.6)$   &  $-8.2^{+2.6}_{-2.5}\ (-7.3)$ \\
        Deep H$_2$ abundance & $\log \rm all H$                                & Uniform($-0.4,-0.02$) & $-0.2^{+0.1}_{-0.1}\ (-0.1)$   & $-0.2^{+0.1}_{-0.1}\ (-0.1)$    &  $-0.14^{+0.06}_{-0.08}\ (-0.14)$ \\
        Scale factor & log scale                                               & LogUniform($0,0.1$)   & $0.01^{+0.09}_{-0.09}\ (0.14)$ & $0.01^{+0.08}_{-0.08}\ (-0.02)$ & $-0.03^{+0.08}_{-0.08}\ (-0.01)$ \\
    \enddata 
    \caption{List of parameters, priors, and results for the parameterized profile retrievals. Median values are given with error bars, and maximum-likelihood values are given in parentheses The error bars on the retrieved medians correspond to the 68$\% / 1\sigma$ confidence interval. In addition to these priors, we required that the atmospheric temperature stay below 6000 K at all pressure levels, and imposed a penalty on maximum mean molecular weights $>2.8 \rm\ amu$. The full corner plots are included in Appendix \ref{app:corner}.}
    \label{tab:parpriors}
\end{deluxetable*}

\begin{deluxetable*}{cccccc}
    \tablehead{\colhead{Name} & Symbol  & \colhead{Prior} & \colhead{Pre-eclipse} & \colhead{Post-eclipse} & \colhead{Combined}}
    \startdata
        Preeclipse log infrared opacity [$\rm cm^{2} g^{-1}$] & $\log \kappa$  & Uni1form($-4,0$)       & $-1.0^{+0.5}_{-0.4}\ (-1.1)$ & -                               & $-0.6^{+0.4}_{-0.5}\ (-0.8)$ \\ 
        Preeclipse log infrared/optical opacity& $\log \gamma$                 & Uniform($0,2$)        & $0.8^{+0.3}_{-0.3}\ (0.7)$   & -                               & $1.3^{+0.4}_{-0.4}\ (1.6)$ \\
        Preeclipse Equilibrium temperature [K] & $\rm T_{equ}$                 & Uniform($1500,5000$)  & $3400^{+360}_{-440}\ (3860)$ & -                               & $2710^{+340}_{-400}\ (2810)$ \\
        Posteclipse log infrared opacity [$\rm cm^{2} g^{-1}$] & $\log \kappa$ & Uniform($-4,0$)       & -                            & $-0.9^{+0.4}_{-0.5}\ (-0.9)$    & $-1.1^{+0.4}_{-0.6}\ (-1.2)$ \\ 
        Posteclipse log infrared/optical opacity & $\log \gamma$               & Uniform($0,3$)        & -                            & $1.6^{+0.4}_{-0.4}\ (2.0)$      & $1.6^{+0.4}_{-0.4}\ (1.9)$ \\
        Posteclipse Equilibrium temperature [K] & $\rm T_{equ}$                & Uniform($1500,5000$)  & -                            & $1980^{+500}_{-320}\ (1710)$    & $2060^{+560}_{-380}\ (1670)$ \\
        $\Delta K_{\rm p}$  [\kms] & $ K_{\rm p}$                                     & Uniform($-40,40$)     & $-4.2^{+4.6}_{-4.7}\ (-1.6)$ & $-6.8^{+4.4}_{-4.3}\ (-6.3)$    & $-5.6^{+3.3}_{-3.2}\ (-6.6)$ \\
        $v_{\rm sys}$ offset [\kms] & $\Delta v_{\rm sys}$                     & Uniform($-20,20$)     & $1.1^{+1.7}_{-1.6}\ (0.2)$   & $-4.1^{+2.1}_{-2.0}\ (-4.1)$    & $1.5^{+1.1}_{-1.2}\ (1.9)$ \\ 
        Inter-epoch velocity offset [\kms] & $\Delta v_{\rm band}$             & Uniform($-10,10$)     & -                            & -                               & $-5.0^{+2.7}_{-2.6}\ (-5.9)$ \\
        Rotational velocity [\kms] & $v_{\rm rot}$                             & Uniform($0,15$)       & $1.7^{+1.5}_{-1.1}\ (0.4)$   & $7.5^{+1.1}_{-1.1}\ (7.6)$      & $5.4^{+1.1}_{-1.3}\ (4.7)$ \\
        Carbon abundance & $\log [\rm C/H]$                                    & Uniform($-2,2$)       & $-0.1^{+0.7}_{-0.6}\ (-0.7)$ & $1.0^{+0.4}_{-0.6}\ (1.3)$      & $0.7^{+0.4}_{-0.6}\ (0.8)$ \\
        Oxygen abundance & $\log \rm [O/H]$                                    & Uniform($-2,2$)       & $0.9^{+0.6}_{-0.9}\ (1.2)$   & $1.1^{+0.4}_{-0.6}\ (1.6)$      & $1.0^{+0.4}_{-0.7}\ (1.0)$ \\
        Metal abundance & $\log \rm [M/H]$                                     & Uniform($-2,2$)       & $-1.4^{+0.8}_{-0.4}\ (-2.0)$ & $-0.7^{+1.2}_{-0.9}\ (-1.3)$    & $-1.1^{+0.9}_{-0.6}\ (-1.5)$ \\
        Scale factor & log scale                                               & LogUniform($0,0.1$)   & $-0.01^{+0.1}_{-0.1}\ (0.2)$ & $0.01^{+0.08}_{-0.08}\ (-0.05)$ & $-0.05^{+0.09}_{-0.08}\ (-0.12)$ \\
    \enddata 
    \caption{List of parameters, priors, and results for the chemical equilibrium retrievals. Median values are given with error bars, and maximum-likelihood values are given in parentheses The error bars on the retrieved medians correspond to the 68$\% / 1\sigma$ confidence interval. In addition to these priors, we required that the atmospheric temperature stay below 6000 K at all pressure levels, and imposed a penalty on maximum mean molecular weights $>2.8 \rm\ amu$. The full corner plots are included in Appendix \ref{app:corner}.}
    \label{tab:eqpriors}
\end{deluxetable*}

\subsection{Retrieval results}

\begin{figure*}
    \centering
    \includegraphics[width=0.95\linewidth]{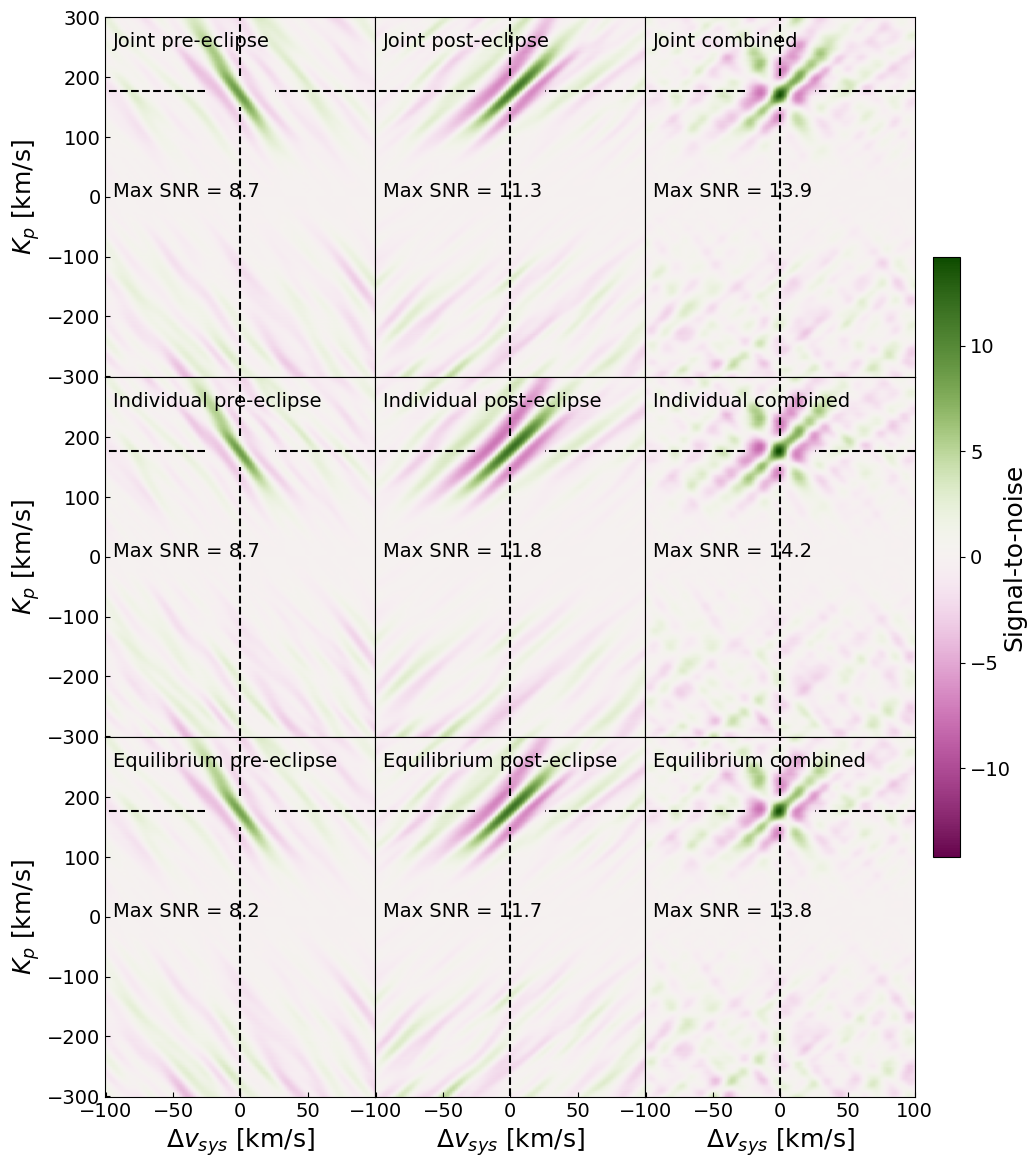}
    
    \caption{Maximum-likelihood \kpvsys\ maps computed using the log-likelihood for the pre-eclipse (left), post-eclipse (center), and combined data sets (right). The top row shows the maximum-likelihood model from the free chemistry joint retrieval, the middle shows the results using the maximum-likelihood models from the free retrieval on the individual epochs, and the bottom shows the models from the joint chemical equilibrium retrieval. The maps are converted to SNR by row-subtracting the \kpvsys\ map and dividing by the \kp$<0$ region. The detection strengths are similar for all three retrieval cases, indicating that the precise retrieval setup is not important to the interpretation of our results and that all of the retrievals are consistent with each other.}
    \label{fig:kpvsys_all}
\end{figure*}

\begin{figure*}
    \centering
    \includegraphics[width=0.95\linewidth]{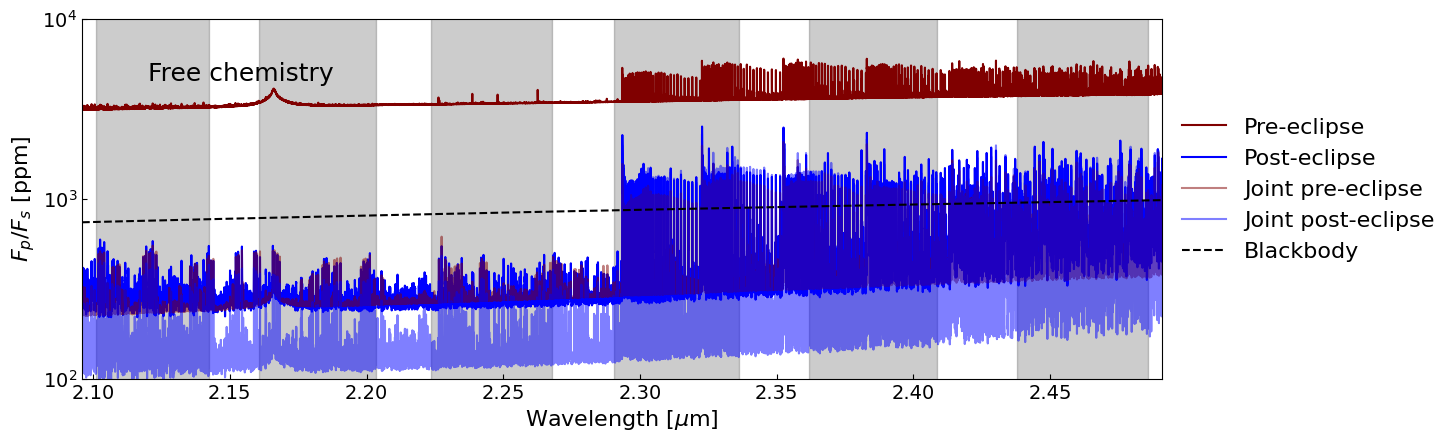}
    \includegraphics[width=0.95\linewidth]{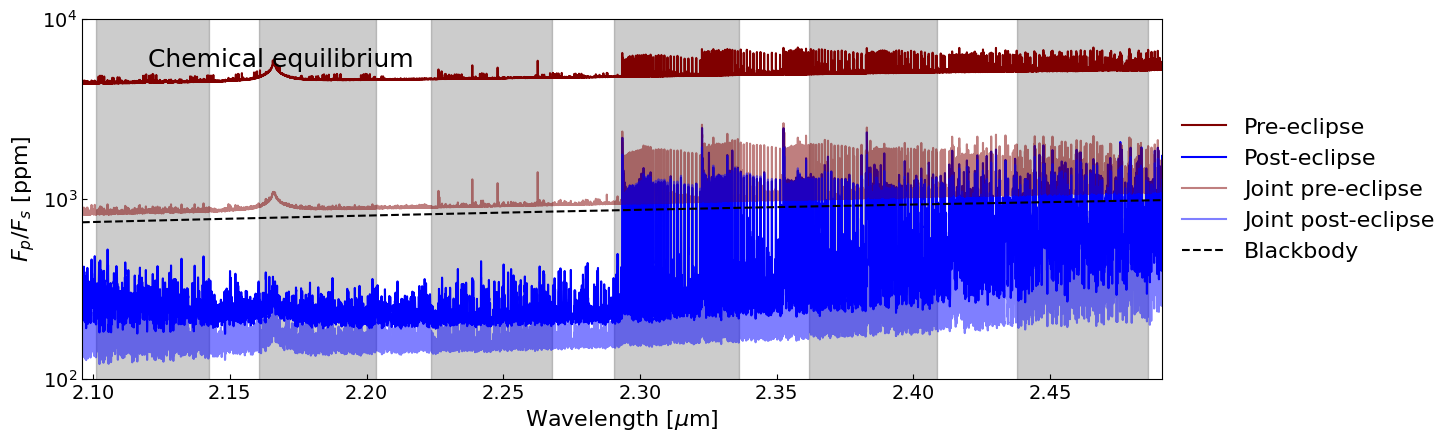}
    \caption{Maximum-likelihood spectrum from the free retrievals (top) and equilibrium retrievals (bottom). The observed orders are shaded in grey. The pre-eclipse data prefer higher continuum levels and lower-amplitude features relative to the continuum compared to the post-eclipse observations. The joint retrievals prefer lower continuum levels at both phases, but are otherwise qualitatively similar to the individual epoch retrievals. CO emission features dominate at wavelengths longer than 2.3\micron, with weaker H$_2$O features at shorter wavelengths. The H$_2$O features appear to be slightly stronger in the post-eclipse spectra compared with pre-eclipse, although the retrieved abundance posteriors (Figure \ref{fig:freecorner}) are consistent.}
    \label{fig:specs}
\end{figure*}

\begin{figure*}
    \centering
    \includegraphics[width=0.95\linewidth]{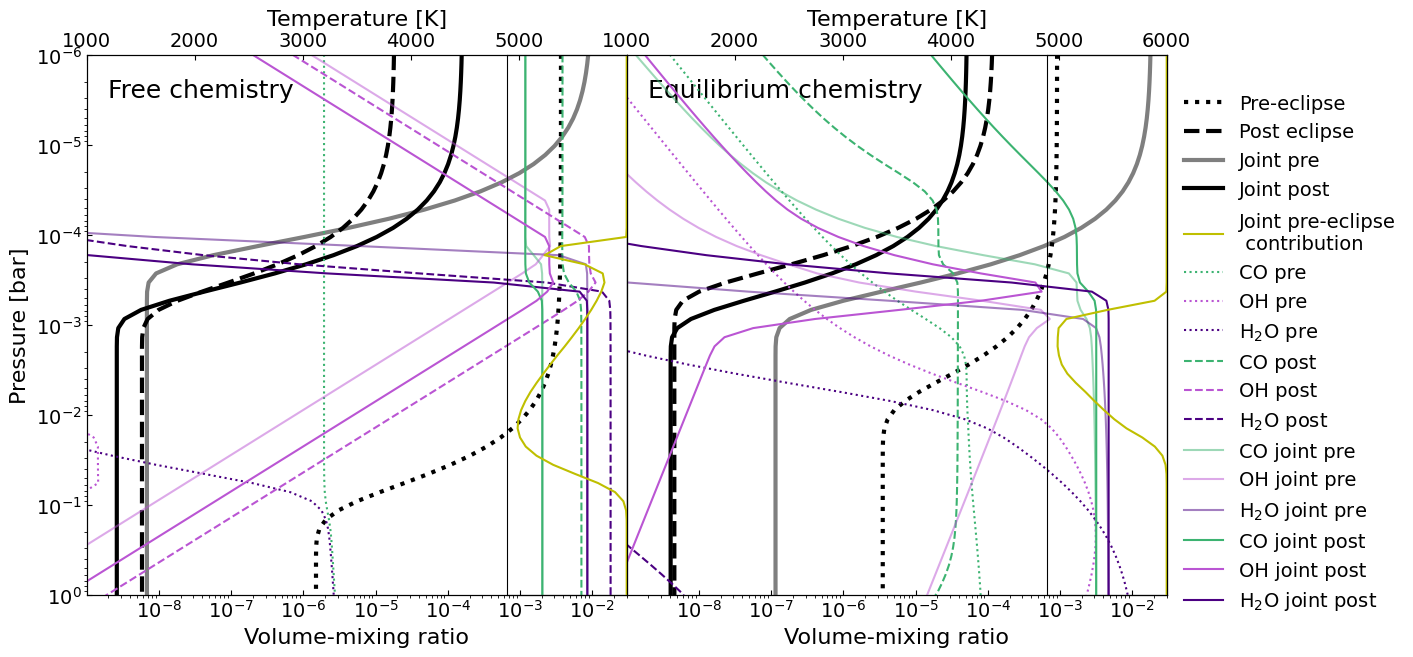}
    \caption{Retrieved maximum-likelihood $P-T$ and mixing profiles for the parameterized free chemistry retrievals (left) and equilibrium chemistry retrievals (right). $P-T$ profiles are shown in black, CO mixing profiles in maroon, H$_2$O profiles in blue, and OH profiles in cyan. Pre-eclipse is shown as dotted lines, post-eclipse as dashed lines, and the joint retrieval as a solid lines. The pre-eclipse profiles in the joint retrieval are shown with lower opacity than the post-eclipse. The emission contribution for the joint pre-eclipse $P-T$ profiles are shown in yellow, and indicate the emission is dominated by the base of the thermal inversion. Both chemistry treatments give similar results for the joint retrievals, which show minimal differences between pre- and post-eclipse phases. The retrieval of the pre-eclipse epoch alone differs from the post-eclipse and joint retrievals, but in a manner consistent with known degeneracies between abundance and $P-T$ parameters, as discussed in \citet{finnerty2026uhj}. These results are consistent with no significant chemical differences between epochs.}
    \label{fig:vmrs}
\end{figure*}

The full corner plots from the retrievals are included in Appendix \ref{app:corner}. Table \ref{tab:parpriors} lists priors and retrieved parameters for the free retrievals, and Table \ref{tab:eqpriors} lists the same for the chemical equilibrium retrievals. Figure \ref{fig:kpvsys_all} shows the \kpvsys\ diagrams from the maximum-likelihood models from the joint retrievals and the individual epoch free retrievals. The resulting maps are consistent for a given epoch, indicating that the chemistry treatment used is not significantly impacting the retrieved spectra or the subsequent interpretation, and that the retrieved maximum-likelihood spectra from the different retrievals are consistent with each other. The retrieved median and maximum-likelihood spectra are plotted in Figure \ref{fig:specs}, and the corresponding retrieved $P-T$ and mixing profiles are shown in Figure \ref{fig:vmrs}. 

The retrieval results for the post-eclipse observations are consistent with those previously reported in \citet{finnerty2025k20,finnerty2026uhj}, to which we refer the reader for a complete discussion. The primary difference compared to \citet{finnerty2026uhj} is in the OH abundance. While \citet{finnerty2026uhj} obtained a bounded constraint on the OH abundance, the retrievals presented here do not return a lower bound, though the marginalized posterior still shows a weak peak at the value preferred in that work. This is consistent with the omission of the three bluest orders from the retrievals presented here, which have the strongest OH opacity features. The omission of these three orders, which are relatively noisy due to tellurics, may also be responsible for the slight increase in the all-molecule SNR in Figure \ref{fig:kpvsys_all} compared to the $\rm SNR\sim10.5$ detection reported in \citet{finnerty2026uhj}. 

The pre-eclipse epoch gives a detection at slightly lower $\rm SNR \sim8.5$ in the \kpvsys\ space, consistent with the reduced phase coverage compared to the post-eclipse epoch. The retrieved posteriors are generally consistent with those obtained from the post-eclipse epoch, but prefer slightly lower molecular abundances. Figure \ref{fig:vmrs} shows that these lower abundances coincide with a hotter maximum-likelihood $P-T$ profile and higher-pressure thermal inversion (see the Appendix for a comparison of the range of $P-T$ profiles drawn from each posterior), which leads to a significantly elevated continuum level in the maximum-likelihood model compared to the pre-eclipse spectrum, plotted in Figure \ref{fig:specs}. The preference for higher continuum flux in the pre-eclipse epoch compared to post-eclipse is less extreme, but still present, in the joint retrievals, and occurs for both the free and chemical equilibrium retrievals. We note that the sensitivity of narrow-bandpass HRCCS analysis to the overall continuum level of the planet in poor due to the loss of continuum information during the detrending process \citep{finnerty2026gj436}. This can make it challenging to distinguish planet models with higher continuum and lower relative line strength from models with lower continuum fluxes and relatively stronger lines, which would explain the apparent discrepancy in Figure \ref{fig:specs}. The joint retrievals force a consistent set of abundances between epochs, breaking this degeneracy and leading to a lower continuum level and higher molecular abundances in the maximum-likelihood pre-eclipse spectrum in those retrievals compared with retrieving the pre-eclipse spectrum on its own. The degeneracy between $P-T$ parameters and absolute abundances can be seen in the corner plots included in the Appendix.

While Figure \ref{fig:kpvsys_all} shows the detection in the combined data set peaks at almost exactly the nominal \kp, the joint free retrieval prefers an offset between bands of $-5.4\pm2.5$ \kms, and the equilibrium retrieval prefers a consistent value. Both retrievals also prefer a \kp\ slightly less than the nominal value, and slightly greater \vsys. This indicates a preference for the post-eclipse spectrum being slightly blueshifted compared to both the pre-eclipse epoch and the nominal ephemeris. Summing the retrieved $\Delta v_{band}$ and \vsys\ gives a value consistent with the retrieved \vsys\ from \citet{finnerty2026uhj}, which also reported a consistent \kp\ value with the results presented here. We note that while the nominal \kp\ listed in Table \ref{tab:props} lists an error of $\pm0.6$ \kms, that value is based on a previous atmospheric detection, and the uncertainty in \kp\ from propagating the uncertainties on the semi-major axis and the orbital period listed in Table \ref{tab:props} is 19 \kms. This suggests that even quite large apparent \kp\ offsets could be a result of poorly constrained stellar properties rather than atmospheric dynamics, and is why we emphasize the offset between the two epochs over changes in the absolute value of \kp\ compared to the ephemeris.  

The offset could be explained by a $\sim30$ minute shift in the orbital phase of \ktb\ compared to the nominal ephemeris due to accumulated period error over the two years between the observations. Such a shift would require period error of order $10^{-5}$ days, a factor of $10^2$ larger than the uncertainty reported in \citet{guerrero2021}. Using the more recent ephemeris reported in \citet{bonidie2026} results in a change in the nominal planet reference frame of at most 0.1 \kms\ in any frame, and would similarly require a $10^2\times$ larger-than-reported uncertainty in order to explain the measured offset between epochs. We therefore disfavor ephemeris error as an explanation for the velocity offset.   

Global circulation patterns provide another possible explanation for the retrieved shift. During the pre-eclipse phase, the afternoon longitudes of \ktb\ (or regions east of the substellar point) are more visible than at post-eclipse phases, where morning longitudes are preferentially visible. While \ktb\ has a reported hotspot offset consistent with zero \citep{dang2025}, a significant day-to-night wind and/or jet on \ktb\ that dominates the emission at these longitudes could lead to a shift of the spectral features probed by HRCCS
at one or both observed phases without necessarily producing a photometric offset \citep{wardenier2023, beltz2022}. In simulations, significant offsets between the location of peak photometric flux and peak line contrast can arise due to both dissociation of molecules and decreased temperature gradients in the hottest regions of UHJs \citep{vansluijs2025sim}. Figure \ref{fig:vmrs} indicates our retrievals prefer significant H$_2$O dissociation in \ktb, with the H$_2$O mixing ratio in all retrieval cases significantly dropping at pressures lower than $\sim1\rm\ mbar$. 

If H$_2$O dissociation is strongest at the substellar point, consistent with the lack of a phase curve offset and previous \textit{JWST} UHJ observations \citep{challener2025}, then the detected H$_2$O features would be arising primarily from the near-terminator regions of \ktb. Pre-eclipse, the afternoon terminator is more visible, and emission from this region should be slightly redshifted due to winds and rotation. Post-eclipse, the morning terminator is most visible, and would be blueshifted by rotation and an equatorial jet, countered by a redshift from any global day-to-night wind. This scenario is consistent with the retrieved velocity parameters, including the inter-epoch offset, but the limited spectral resolution and large gap in phase coverage during secondary eclipse precludes a definitive interpretation. 

\subsection{Molecular detections and offsets}

\begin{figure*}
    \centering
    \includegraphics[width=0.95\linewidth]{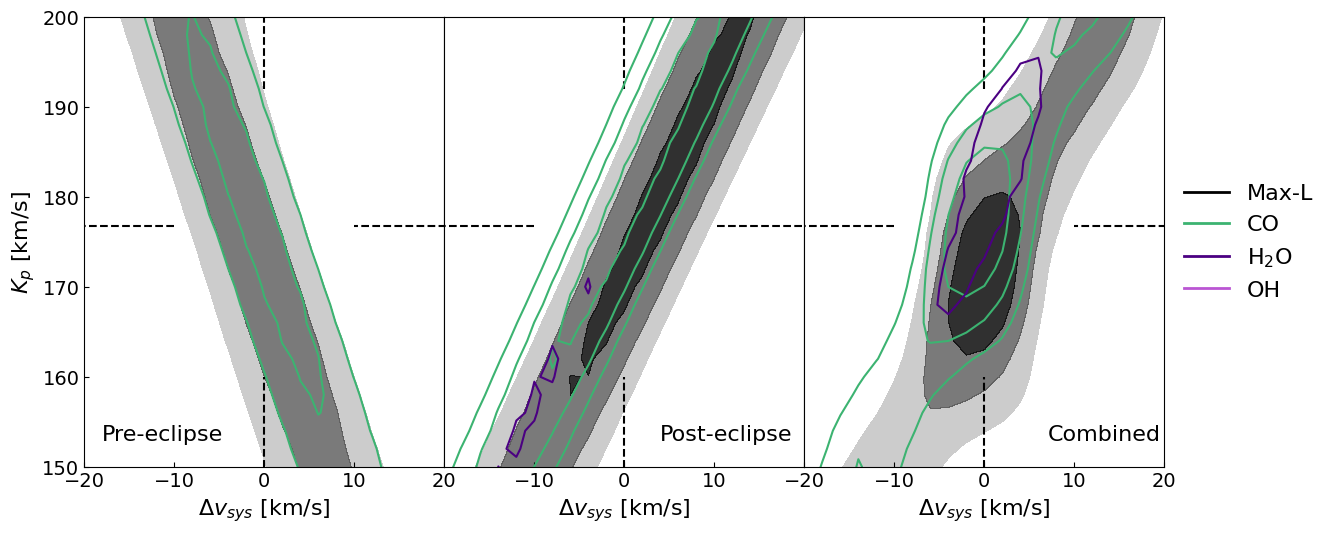}
    
    \caption{\kpvsys\ contour maps for different molecules computed using the log-likelihood for the pre-eclipse (left), post-eclipse (center), and combined data sets (right). The maximum-likelihood model is shown in filled black, CO in green, H$_2$O in purple, and OH in magenta. Contour levels are $\rm SNR = 3,6,9$. The maps are converted to SNR by row-subtracting the \kpvsys\ map and dividing by the \kp$<0$ region, then zoomed for plotting. CO is strongly detected in both epochs, dominating the overall detection of \ktb. H$_2$O is weakly detected post-eclipse, but is not significantly detected pre-eclipse. OH is not detected in either epoch, but produces a weak peak in the post-eclipse data. The single-molecule models prefer a slightly higher \kp\ than the all molecule model in all cases, but there does not appear to be a significant offset between CO and H$_2$O.   }
    \label{fig:kpvsys_mols}
\end{figure*}

We assess the detection of CO, H$_2$O, and OH individually by computing \kpvsys\ maps with planet models based on the maximum-likelihood parameters from the joint free chemistry retrieval, in which we set the abundances of the species being assessed to $10^{-3}$ and all others to 0. The resulting maps are presented in Figure \ref{fig:kpvsys_mols}. In both epochs, CO is clearly detected and dominates the overall detection strength, consistent with expectations based on the CO-dominated maximum-likelihood spectra shown in Figure \ref{fig:specs}. 

H$_2$O is weakly detected in the post-eclipse data, and is at best marginally detected in the pre-eclipse data. The post-eclipse result is consistent with previous analyses of these data \citep{finnerty2025k20, finnerty2026uhj}. The weaker detection in the post-eclipse data is consistent with the weaker preference for H$_2$O in the post-eclipse posterior and the weaker H$_2$O features compared with CO for the post-eclipse spectra plotted in Figure \ref{fig:specs}. However, the overall detection of \ktb\ in the pre-eclipse data is weaker compared to the post-eclipse data. It is therefore unclear whether the apparent difference in H$_2$O between epochs is physically significant, or simply a result of the H$_2$O features being below the noise threshold of the lower-quality pre-eclipse data set. We investigate this further in Section \ref{sec:time}. 

We note that the retrievals and cross-correlation analysis provide somewhat different information, with implications for the interpretations of the presented molecular detections. The single-species cross-correlation analysis measures whether the data contain the spectral features of that species near the expected reference frame of the planet. In the retrieval analysis, a comparison of the log-likelihood with and without significant opacity from a species (or a comparison of the Bayesian evidence when excluding a species) indicates whether including that opacity source improves the overall fit quality of the model, which may or may not correspond to a constrained abundance posterior. A constrained abundance posterior further indicates that an opacity source is required to fit the data, rather than offering a marginal improvement to the fit. In cases of species with well resolved spectral features (e.g. CO, OH) we expect this distinction is unlikely to be significant, as the only way an such a species can improve the fit quality in the retrieval analysis is through resolved spectral lines, which the cross-correlation analysis also detects.

However, a number of species of interest in HRCCS retrievals (e.g. H$_2$O, CH$_4$) have very dense forests of spectral features, which can form an effective pseudo-continuum. It may therefore be possible that these species are preferred in a retrieval analysis because of the effect on the model continuum, rather than a preference for the spectral lines. Tchida et al. (in prep.) demonstrates this in the case of TiO in the $H$ band. This effect may lead to an apparent abundance constraint from a retrieval with no corresponding detection in the per-species cross-correlation maps. Additionally, if such a species is included in the full retrieval model, single-molecule templates for other species may actually under-estimate the detection strength, as omitting the pseudo-continuum species creates an additional model mismatch compared to an all-species model. A leave-one-out cross-correlation approach reduces this risk \citep{finnerty2024}. 

Such a continuum-driven constraint is not necessarily non-physical, but should be interpreted cautiously, as uniquely attributing broad spectral features to a particular species is a significant challenge \citep{welbanks2026}. The contrast between the abundance constraints in our retrievals and the weak H$_2$O detections in Figure \ref{fig:kpvsys_mols} suggests such an effect may be contributing to the retrievals' H$_2$O preference. In this case, a weak H$_2$O contribution is consistent with the expected physical and chemical properties of KELT-20~b, which along with the weak \kpvsys\ detection in the combined data gives us confidence that the retrievals' preference is physically significant. 

Velocity offsets between species may offer a additional opportunity for measuring global circulation and chemical inhomogeneities \citep{brogi2023, smith2024}. In this case, the marginal nature of the H$_2$O and OH features in the \kpvsys\ maps (Figure \ref{fig:kpvsys_mols}) is of insufficient sensitivity to make such inferences. Wider wavelength coverage to better constrain the weak H$_2$O and OH features would significantly improve these detections and enable robust measurement of inter-species velocity differences.

\section{Time series analysis}\label{sec:time}

\subsection{Motivation}
Comparing the retrieved pre- and post-eclipse spectra provides a probe of asymmetries about the substellar point on \ktb. Such asymmetries are expected in the event of a significant hotspot offset, but existing phase curve observations for \ktb\ prefer a negligible hotspot offset from the substellar point \citep{dang2025}. In this scenario, we expect the atmosphere to be relatively symmetric about the substellar point, resulting in pre- and post-eclipse spectra being very similar for a given phase difference from eclipse, with changes in the spectrum tracking this phase difference. Modifying our retrieval framework to change the planet spectrum continuously with phase, as opposed to generating separate pre/post-eclipse planet spectra, would involve significant development and require making assumptions about how the planet spectrum could change with phase. In this work, we take a simpler approach based on changes in the log-likelihood with phase for a fixed template, which informs whether and what kind of modifications to retrieval frameworks may be needed in order to encapsulate 3D effects in UHJs. 

For a planet with a much brighter dayside than nightside, we expect the atmospheric detection strength should track the visibility of the dayside. In low resolution spectroscopic or photometric observations, a non-homogeneous dayside which is hottest at the substellar point should compound the effect of the visibility, leading to a significantly stronger detection for observations close to eclipse compared to observations at quadrature.  For high resolution spectroscopy, this effect is complicated by the fact that HRCCS is sensitive to the strength of spectral features, rather than the overall flux level, and therefore will trace regions with large $P-T$ gradients, while missing isothermal regions of the planet with higher absolute temperatures \citep{vansluijs2025sim}, which dominate the broad-band phase curve. Nevertheless, this general pattern of the detection strength decreasing further from eclipse has been clearly observed in both WASP-121~b \citep{hoeijmakers2024} and \knb\ \citep{zhang2026} with high-resolution optical spectroscopy. Other works have explored changes in molecular absorption signatures over the primary transit \citep{wardenier2024, biassoni2026}. 

The stability of CO can be used to isolate these global phase-dependent changes in the cross-correlation strength from changes due to chemical inhomogeneities \citep{savel2023}. The CO triple bond is extremely stable, and dissociation is limited even for UHJs with $\rm T_{eq}\sim2500\ K$, resulting in homogeneous global CO abundance \citep{wardenier2025}. The detection strength for CO can therefore be used as a proxy for the net effects of visibility, $P-T$ contrast, and observing conditions on the detection strength. Other species, particularly H$_2$O, will be similarly impacted by these effects, but may additionally show phase-dependent changes due to dissociation, leading to a worse detection of H$_2$O relative to CO in regions where H$_2$O dissociation is significant. 

\subsection{Time series construction}

\begin{figure*}
    \centering
    \includegraphics[width=0.32\linewidth]{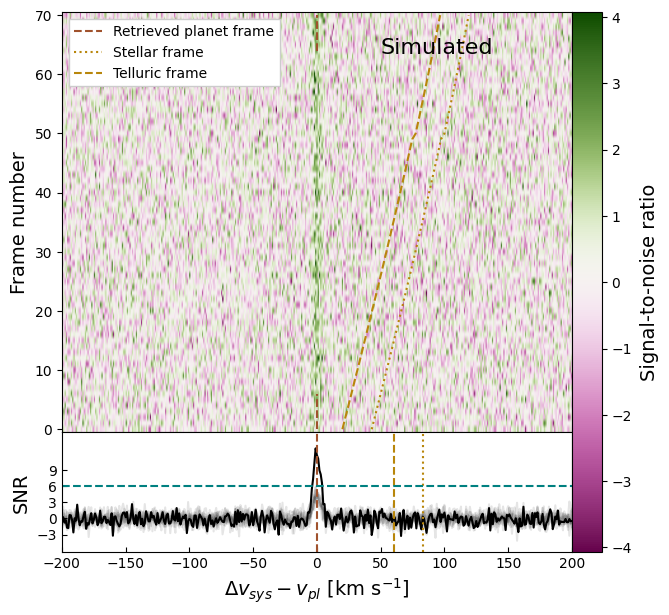}
    \includegraphics[width=0.63\linewidth]{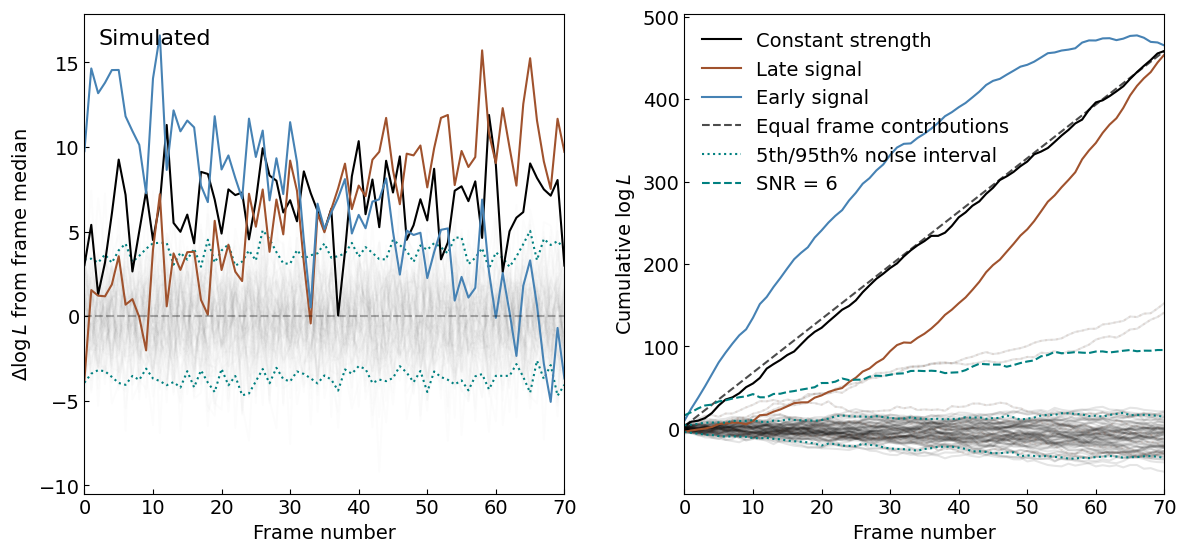}
    \caption{Simulated time series analysis. The left panel shows a simulated 2D log-likelihood map for a signal of constant strength. The center and left panels compare signals of constant strength (black) with a signal that starts at zero and accumulates linearly over the time series (orange) and a signal that starts at maximum strength and drops to zero over the time series (blue). While the per-frame log-likelihoods are noisy, the cumulative log-likelihoods show clear differences in shape, providing a potential diagnostic of how an HRCCS planet signal evolves in time. The faint gray lines in the middle and right panels show the tracks for velocities offset by a constant value from the nominal reference frame. The SNR = 6 threshold is calculated as $6\times$ the standard deviation of the tracks at least 50 \kms\ from the nominal planetary reference frame. }
    \label{fig:schematic}
\end{figure*}

Log-likelihoods in HRCCS retrievals are computed for each individual order in each frame, and then summed to produce a total log-L value. This make it trivial to compute the per-frame log-likelihood for a given model by simply omitting the sum over frames. This provides a straightforward approach for assessing how the log-likelihood associated with given planet model builds over the duration of the observed time series. Comparing the results from a CO-only template with an H$_2$O-only template can provide a quantitative way to assess temporal changes in the relative feature strengths of different species.

Specifically, for a given planet model, we compute the log-likelihood for that planet model for each frame, assuming the maximum-likelihood \kp\ and a range of \vsys\ values. This results in a 2D log-likelihood map of shape $n_{frame} \times n_{v_{sys}}$. Each frame may have a different baseline log-likelihood, so for each frame we subtract the median of the log-likelihoods with $|v_{sys}| > 50$ \kms. The resulting normalized map reflects the preference for the planet model as a function of offset from the nominal planetary reference frame within each individual frame. For offsets similar to or smaller than the instrument resolution, $|v_{sys}|<v_{res}$, we expect to see a higher log-likelihood due to the model matching the planet features in the data, while log-likelihoods far from the planet reference frame should reflect noise. Figure \ref{fig:schematic} presents a fully synthetic example of such a map, demonstrating what would be considered a significant planet detection, where we have divided by the standard deviation far from the planet reference frame to convert to a signal-to-noise map. The right panels of Figure \ref{fig:schematic} compare a constant-strength signal (black) with signals that increase or decrease in strength over the time series (orange/blue, respectively).

From the 2D maps alone it can be difficult to assess whether the detection strength is changing in time. The center panel of Figure \ref{fig:schematic} shows a 1D version of the map, where we have binned the \vsys\ axis to approximately the instrument resolution and plotted the log-likelihood for each \vsys\ bin versus frame number. Tracks far from the reference frame of the planet are primarily noise and center on 0, while the track closest to the planet reference frame is consistently around the 95\% upper bound of the distribution. The right panel shows the resulting cumulative log-likelihood, where the growth of the signal is clear, quickly exceeding the range of sums taken along other velocities. In these plots, we compare a constant-strength signals with a signal that starts at maximum strength and drops to zero at the end of the time series and with a signal that starts at zero strength and increases over the observations.

The shape of the cumulative log-likelihood sum along the planet reference frame reflects how the signal is distributed within the data. If each frame provides an equally good detection of the template, the $\Delta\log L$ compared with a velocity offset will be the same for every frame, and the cumulative log-likelihood will build linearly.  A signal which is strong early in the time series and weak later on will lead to a concave cumulative distribution, while a signal that is stronger at later times will produce a convex distribution. A signal confined to a single frame would produce a step-function cumulative distribution, providing a potential diagnostic for when an individual frame is overly influencing the overall detection. 

Whether two sets of samples arise from the same underlying distribution is a well-studied problem in statistics. The Kolmogorov-Smirnov test, Kuiper's test, and the Anderson-Darling test all provide quantitative test statistics for this purpose. These tests may enable a quantitative interpretation of apparent differences in the cumulative distributions plotted in the right panel of Figure \ref{fig:schematic}. Which test is most appropriate in this application is beyond the scope of this work. 



\subsection{Test simulations}

\begin{figure*}
    \centering
    \includegraphics[width=0.32\linewidth]{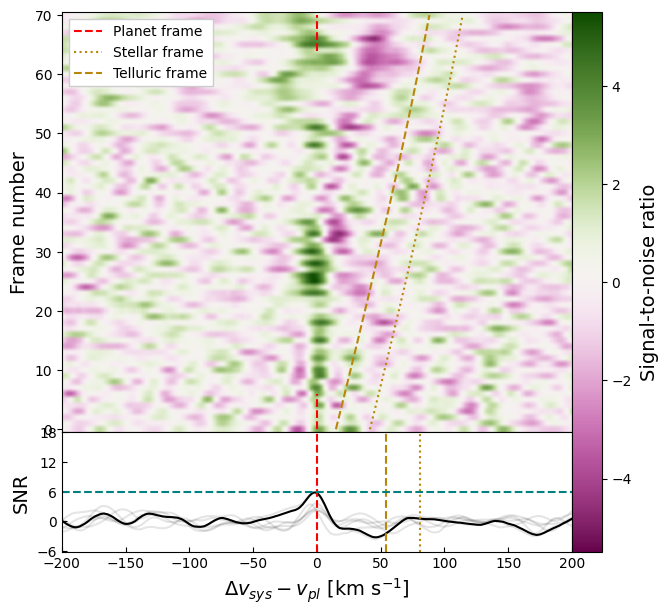}
    \includegraphics[width=0.63\linewidth]{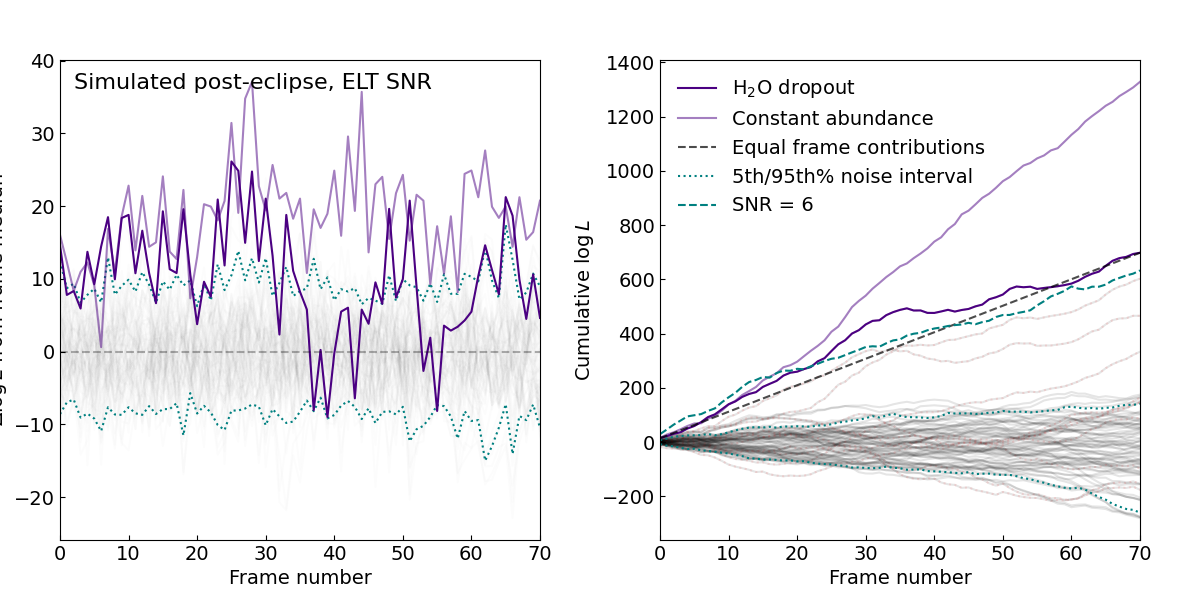}
    \includegraphics[width=0.32\linewidth]{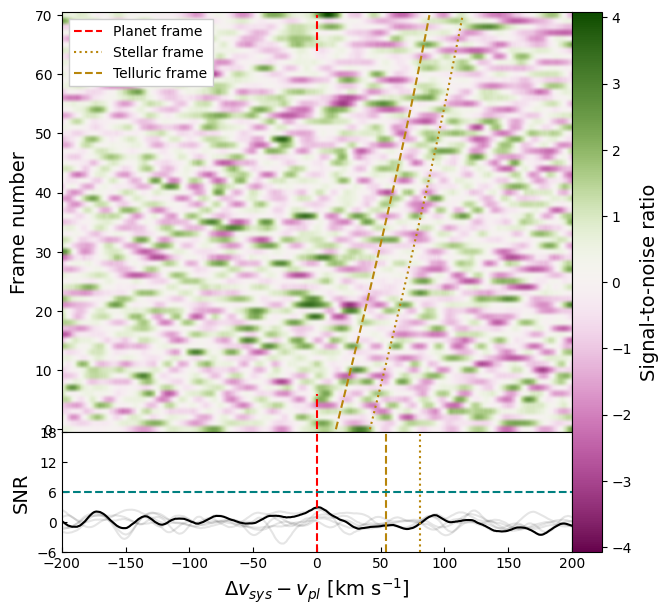}
    \includegraphics[width=0.63\linewidth]{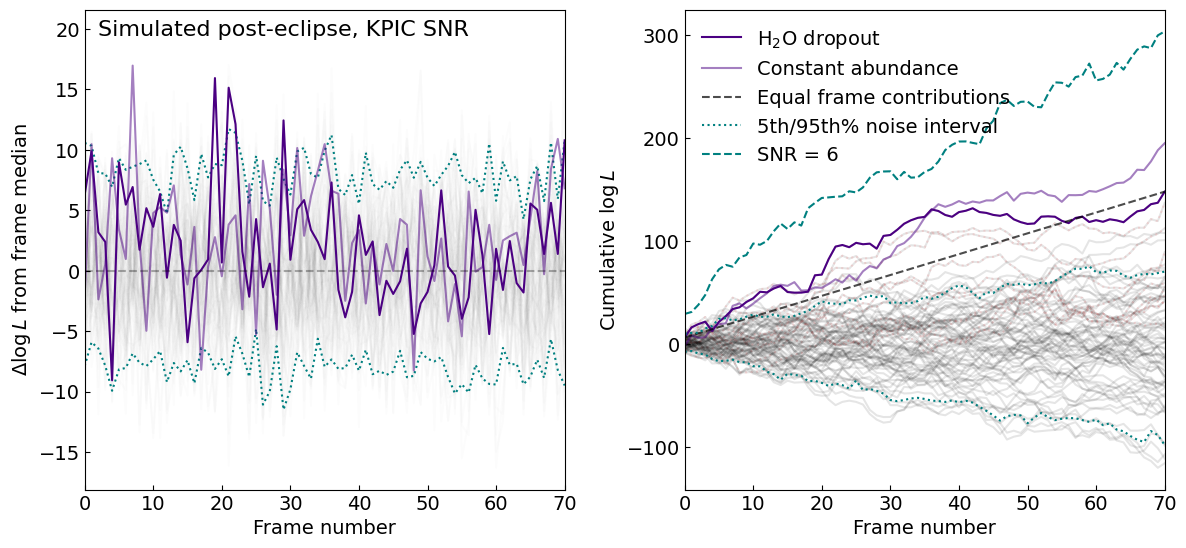}
    \caption{Time series analysis of the H$_2$O signal in simulated observations, in which the planetary H$_2$O abundance is set to zero at the midpoint of the time series. The panels are the same as those in Figure \ref{fig:schematic}. The top shows a high-SNR case, $10\times$ better than the actual pre-eclipse observations, similar to what might be achieved with ELTs. The peak in the 2D time series clearly disappears at the halfway point, which can be seen in the 1D slices plotted in the center column. This produces a clear kink in the cumulative log-likelihood in the rightmost column. The bottom row shows simulations with a similar noise level to the KPIC observations. No dropout is evident, but the signal appears to become marginally weaker in latter frames. This suggests our current observations would not detect even extreme changes in spectral feature strength with phase, though such changes could potentially bias the retrieved abundances. ELT observations, in contrast, could be significantly biased in abundance inferences if the temporal evolution of the planet spectrum is neglected. We note that the single-frame detection strength is quite noisy, even in the high-SNR case, which motivates our use of the cumulative distribution. In the high-SNR case, the residual H$_2$O features at the end of the time series may be related to the use of PCA.}
    \label{fig:injtests}
\end{figure*}

To determine the sensitivity of the time series analysis above, we performed tests with two fully simulated observations. The simulated observation times, airmasses, and orbital phases were chosen to match the post-eclipse observations of \ktb. For each test we generated a fully synthetic observation based on the maximum-likelihood parameters from the joint retrieval post-eclipse, but set the H$_2$O abundance to zero halfway through the time series.  Such a discontinuity in the observed spectrum is physically implausible, but provides a useful limiting case to assess the sensitivity of this approach to extreme changes in the observed spectrum over time. We generated one synthetic time series with SNR similar to the observations, and a second time series with $10\times$ higher SNR, similar to what might be achieved with ELTs, assuming a $16\times$ increase in collecting area for a 40 m telescope compared to the 10 m Keck Telescope and a top-of-atmosphere throughput $\sim20\%$ for the ELT-mounted spectrograph. The SNR for each individual frame is allowed to vary from the average SNR in the observations as a Gaussian with $\sigma = 15\%$, replicating frame-to-frame variations in seeing/fiber coupling. The star+planet time series is multiplied by a telluric transmission spectrum from the Planetary Spectrum Generator \citep{psg}, which is scaled to match the airmass at the time of each frame. We then performed the time series analysis as described above, using a H$_2$O-only template to assess changes in the strength of H$_2$O features between frames. For the case matched to the observation SNR, we omitted six principal components in order to match the data processing of the observations, while for the high-SNR case we omitted only two principal components, as omitting additional components showed indications of significant self-subtraction of the more clearly detected planet signal. The results of this analysis are shown in Figure \ref{fig:injtests}.

These simulations are intended to capture the main physical factors impacting our observations, but with completely known inputs. In reality, mismatches between the planet template and the true planet spectrum, errors in the telluric or stellar models, and/or non-Gaussian noise sources will all make measuring changes in the spectroscopic time series more challenging than these simulations indicate. A failure to detect such changes in these simulations therefore strongly suggests that observations of similar signal-to-noise would be similarly insensitive, and a marginal detection for simulations suggests a need for caution in interpreting similar observations.

For the high-SNR simulated time series, the point at which the H$_2$O features disappear is obvious by eye in Figure \ref{fig:injtests}. The dropout case results in a final cumulative log-likelihood value approximately half of the value for the constant-abundance case, indicating this cumulative log-likelihood is quantitatively tracking the strength of H$_2$O features in the data relative to those in the correlation template. While a molecular feature suddenly disappearing is an extreme test case and unlikely to occur in real planets, the clarity of the disappearance suggests that at ELT sensitivities more modest changes in abundance with phase will still be easily detectable. 

The high-SNR 2D cross-correlation map shown in the upper left panel of Figure \ref{fig:injtests} also shows two non-planetary features which we believe are artifacts of the PCA used for telluric correction. First, there is a significant positive feature in the nominal reference frame of the planet towards the end of the time series, after the H$_2$O opacity has been removed, where we expect to see no significant features. The strength of this feature relative to the planet signal increases as the number of omitted PCs increases. If the PCA is fitting a combination of telluric features and planetary H$_2$O features as additional principal components are dropped, this could lead to the telluric correction effectively re-injecting the planetary H$_2$O spectrum into portions of the time series where it is absent. Secondly, there is a significant negative feature, most prominent in the second half of the time series, which is increasingly redshifted relative to the planet reference frame. As more PCs are dropped, a similar feature is also present in the first half of the time series, forming a ``C'' shaped negative feature slightly redshifted from the planet reference frame. Similar negative features are also seen in the constant-abundance case, but are generally symmetric about the planet reference frame.

That both of these features appear to increase in strength with the number of omitted principal components suggests the PCA is responsible for their presence. PCA is used to remove signals which vary over the time series, which are assumed to be primarily telluric or instrumental. The phase-dependent change in the planet spectrum adds another source of temporal variability, and at high SNR it is plausible that the PCA is fitting for this variation as it fits the tellurics. These results suggest a further examination of the impacts of PCA on high-SNR observations and phase-dependent spectral changes is warranted, but such a focused examination is beyond the scope of this work. 

In contrast to the high-SNR simulations, the simulations with SNR similar to current KPIC observations show no clear indication that the H$_2$O signal varies with phase within the time seires, and summing over the full time series simply suggests a tentative H$_2$O detection in both the dropout and constant-abundance cases. This result suggests that the KPIC observations would not be sensitive to even extreme changes in H$_2$O feature strength over the time series.

\begin{figure*}
    \centering
    \includegraphics[width=0.95\linewidth]{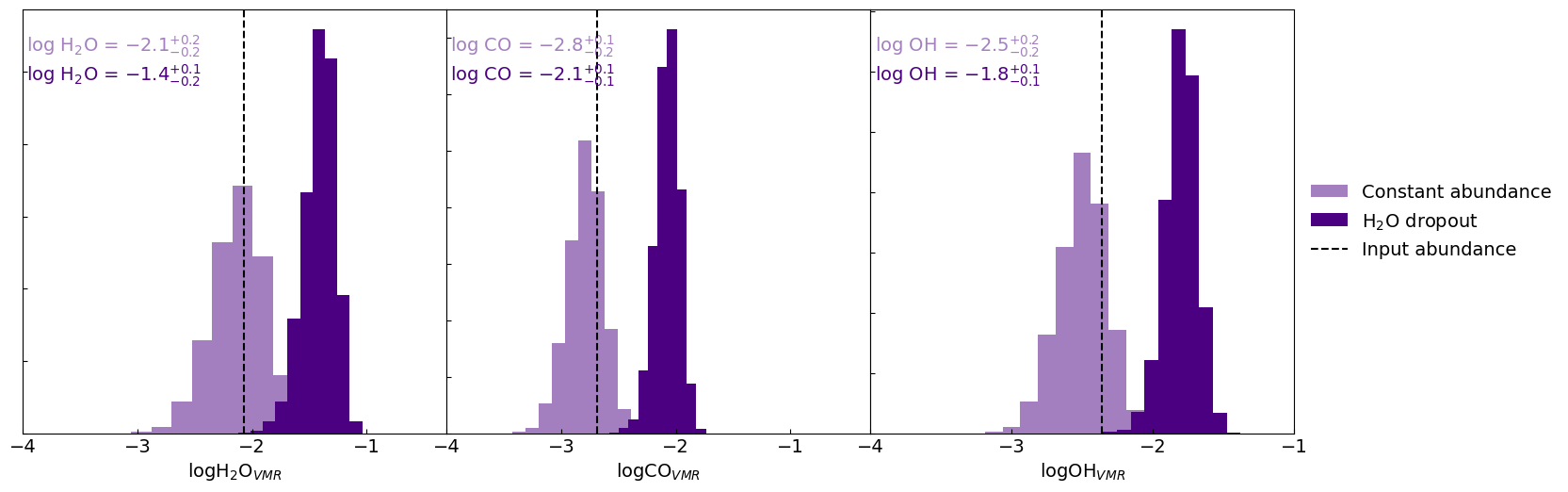}
    \caption{Retrieved posteriors for the deep atmosphere H$_2$O abundance, CO abundance, and peak OH abundance from the simulated retrievals. The constant-abundance case returns a posterior in good agreement with the input values. In contrast, the H$_2$O dropout case prefers the same abundance ratios, but with consistently higher absolute abundances. This indicates that time-varying feature strengths may not map cleanly to changes in abundance posteriors. }
    \label{fig:simabunds}
\end{figure*}

We also ran retrievals on the high-SNR simulated data sets to assess how the change in the H$_2$O feature strength would impact retrieved abundances. The molecular abundance posteriors are plotted in Figure \ref{fig:simabunds}. The constant H$_2$O abundance case recovered the input abundances within the $\pm34\%$ confidence interval of the retrieved posterior. In the dropout case, the retrieved ratios of H$_2$O, CO, and OH abundances were the same, but all abundances were increased by 0.7 dex compared to the input abundances. The resulting increase in feature strength was counteracted by an increased equilibrium temperature, which dissociates more water, reducing the strength of those features. These results suggest that abundance ratios may be robust against 3D effects, but that degeneracies between abundances, temperatures, and 3D effects can potentially lead to significant discrepancies in absolute abundances in high-resolution retrievals. 

\subsection{Application to observations of KELT-20~b}

\begin{figure*}
    \centering
    \includegraphics[width=0.95\linewidth]{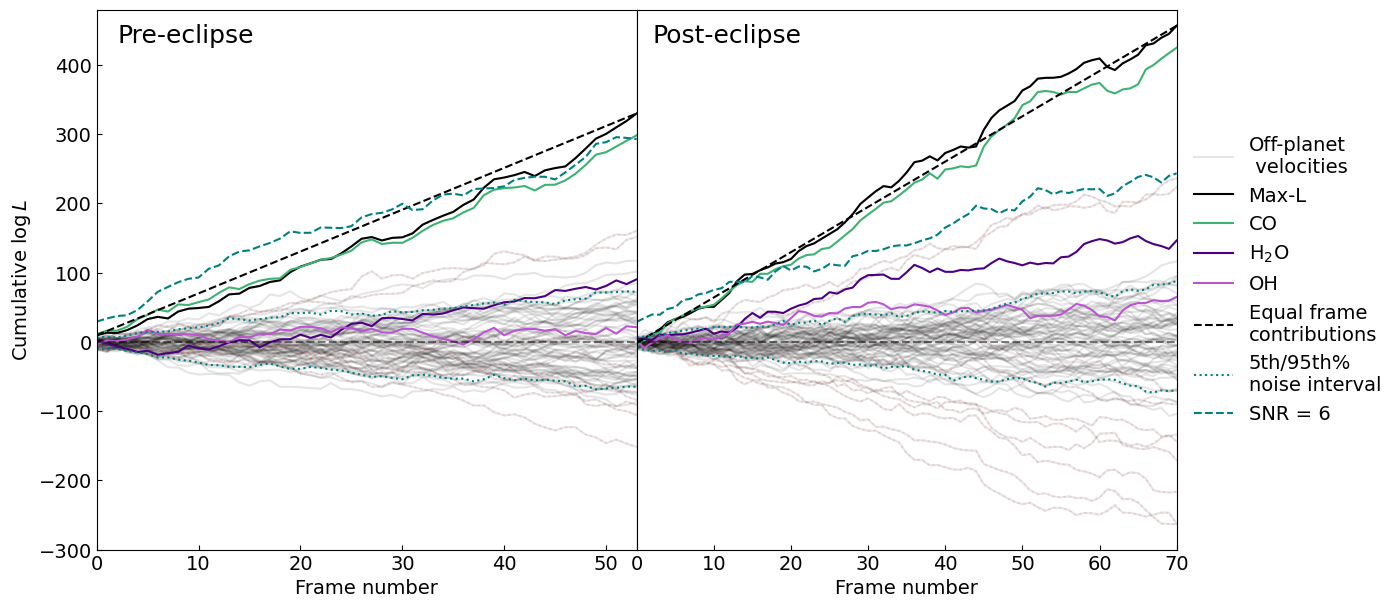}
    \caption{Cumulative log-likelihood tracks for individual molecules. For both epochs, the CO signal initially accumulates consistently, but becomes noisier at the end of the time series. For H$_2$O, the pre-eclipse time series shows a marginal signal by the end of the time series, which builds later in the sequence despite the CO detection becoming noiseier. The post-eclipse H$_2$O track, in contrast, builds relatively quickly, and then weakens where the CO signal also weakens. The light gray lines show tracks offset from the nominal planetary reference frame, which we use to estimate the noise levels.}
    \label{fig:coh2o_tracks}
\end{figure*}

While the simulations suggest our observations lack the necessary sensitivity to identify phase-dependent changes in the H$_2$O feature strength within a single observation epoch, we still present the cumulative log-likelihoods for our observations in Figure \ref{fig:coh2o_tracks}. Whether the H$_2$O/CO feature ratio  is a useful diagnostic, or how it should be interpreted in terms of global circulation patterns, is beyond the scope of this work, where we focus on the feasibility and procedure for this type of analysis. We compute the cumulative log-likelihood for each of the maximum likelihood model and models with only H$_2$O, CO, and OH opacity for both pre- and post-eclipse phases, with $P-T$ parameters based on the joint retrieval. 

For both the pre- and post-eclipse observations, the CO signal is consistent through most of the time series and tracks the cumulative likelihood of the maximum-likelihood model, consistent with CO dominating the total detection of \ktb. In the pre-eclipse data, a marginal H$_2$O signal just above the 95\% confidence interval is evident by the end of the observations, accumulating mostly in the latter part of the time series, despite the noisier CO detection in those frames. In the post-eclipse data, the total H$_2$O signal is stronger and builds earlier in the time series, with an increase in noise at a point similar to the noise increase seen for CO. 

Interpreting the time series as changes in the H$_2$O/CO feature strength would suggest H$_2$O features become slightly stronger relative to CO closer to secondary eclipse. This is at odds with our expectation that H$_2$O dissociation is strongest at the substellar point due to the lack of a significant hotspot offset \citep{dang2025}. This difference, however, is well within the range of the noise tracks, and we therefore do not believe it is physically significant. 

We note that the quantitative detection strengths from the cumulative log-likelihoods are generally consistent with the signal-to-noise from the \kpvsys\ maps in Figure \ref{fig:kpvsys_all}, despite a substantially different approach to noise estimation. This consistency increases our confidence that this analysis approach is accurately capturing the planet signal and properly reflecting the associated uncertainties.

While we do not see evidence for changes in the H$_2$O feature strength within a single observation, comparing the pre- and post-eclipse retrieved spectra plotted in Figure \ref{fig:specs} suggests H$_2$O features are more prominent in the post-eclipse spectrum of \ktb. Similarly, Figure \ref{fig:kpvsys_mols} shows a weak H$_2$O feature in the post-eclipse epoch at the expected location in the \kpvsys\ space, which is not present in the pre-eclipse data. Whether this apparent change in detection strength is physically significant cannot be determined with the available data. We note that the combined \kpvsys\ map in Figure \ref{fig:kpvsys_mols} shows a significantly clearer H$_2$O detection is obtained by combining both data sets, suggesting both epochs support weak H$_2$O features, which is consistent with the retrieved spectra in Figure \ref{fig:specs}. The pre-eclipse data were of marginally higher per-exposure SNR than the post-eclipse, but the velocity coverage of the post-eclipse epoch was significantly smaller, and the total strength of the pre-eclipse detection is significantly lower than the post-eclipse detection. What appears to be weaker H$_2$O features pre-eclipse may instead be an artifact of poor SNR and/or increased PCA-driven removal of planet features with smaller observed velocity changes.

\section{Discussion}\label{sec:disc}

\subsection{Prospects for constraining 3D effects}

Global circulation models (GCMs) generally predict little to no hotspot offset in UHJs, particularly if magnetic drag resulting from partial ionization of the atmosphere is significant \citep{beltz2022, beltz2024}. \citet{dang2025} reported no offset in the infrared phase curve of \ktb, consistent with these models. \citet{bonidie2026} recently reported a slightly hotter pre-eclipse $P-T$ profile from optical emission observations of \ktb, which is qualitatively consistent with the results of our joint retrievals shown in Figure \ref{fig:vmrs}. These results suggest the evening regions of \ktb\ may be slightly hotter than the morning regions, but the lack of a significant phase curve offset suggests that the dayside thermal structure is generally symmetric about the substellar point.


The relatively limited phase coverage of these observations may also have limited our ability to constrain 3D effects. The maximum phase difference over our observations is only 20\% of the orbit of \ktb, with a substantial gap in the middle due to the secondary eclipse. As a result, most of the longitudes visible to us at the start of the pre-eclipse observations are still visible at the end of the post-eclipse observations, and we would only expect to see differences between the pre- and post-eclipse spectra in the presence of very strong asymmetries about the substellar point. The relatively long (3.5 day) orbital period of \ktb\ compared with other UHJs poses a particular challenge in this regard, as obtaining wider phase coverage requires a proportionally larger investment of telescope time for \ktb\ compared to hotter UHJs.

Observations of UHJs with broader phase coverage have found dramatic changes in the planet spectrum with phase. \citet{mraz2024} reported a tentative detection of CO in absorption in post-transit observations of the UHJ \wtb, consistent with expectations that the dayside thermal inversion seen in UHJs does not persist to the nightside \citep{beltz2022}. Observations from post-transit to pre-eclipse of \knb\ have found the inverted dayside is detectable over nearly the entire planetary orbit, but that the strength of spectral features and wind-induced offsets change significantly with phase \citep{zhang2026}. These results suggest comparing post-transit and pre-eclipse observations of UHJs may be a more promising avenue to constraining global circulation patterns than comparing pre- and post-eclipse phases. 

In transmission observations of the UHJ WASP-189~b, \citet{prinoth2023} fit a time-varying feature strength and velocity for individual species. This approach requires assumptions about how the signal evolves in time and fits for each individual species. In contrast, the approach we present makes no explicit assumptions about how the signal evolves and only requires computing the cross-correlation for each species. There are advantages to both approaches. Assuming a functional form for the time evolution and performing a fit is significantly more computationally intensive, but with appropriate choice of model the results may be easier to interpret than the purely empirical approach we present. On the other hand, the lack of assumptions in the empirical approach may be useful for identifying unexpected temporal behavior and ensuring chosen analytical models are appropriate. This flexibility may be particularly valuable for emission observations, where a variety of astrophysical and observational factors can all impact detection strength simultaneously, while in emission the well-characterized observation geometry may make the analytical approach more appropriate. 

\subsection{Implications for composition retrieval}

Our results are consistent with no significant discrepancies in the H$_2$O or CO abundance in the atmosphere of \ktb\ between pre- and post-eclipse phases. This is consistent with expectations for a planet lacking a significant hotspot offset, indicating an atmosphere that is close to symmetric about the substellar point. In both pre and post-eclipse epochs, frames close to secondary eclipse contribute to the overall H$_2$O detection, indicating that regions of significant H$_2$O emission remain visible even for observations centered close to the substellar point. 

Our retrievals on simulated high-SNR observations suggest that varying H$_2$O feature strength with phase might not result in a straightforward change to the retrieved H$_2$O abundance. The variable-H$_2$O simulations preferred similar relative deep-atmosphere abundances for H$_2$O, CO, and OH compared with the constant-abundance simulations, but shifted the absolute abundances up by 0.7 dex. The retrieved $P-T$ profile in the variable abundance case was significantly hotter, leading to stronger H$_2$O dissociation and weaker features compared with CO. \citet{finnerty2026uhj} discussed degeneracies between the $P-T$ profile and abundances leading to uncertainty in C/O ratios and metallicity in the presence of significant dissociation. The simulations presented here suggest spatial abundance gradients can have a similar impact on retrieved abundances to dissociation, and that high signal-to-noise alone is not sufficient to break these degeneracies. Observations of UHJs covering wider bandpasses \citep[e.g.][]{brogi2023, smith2024, kanumalla2026} have generally had more success in precisely constraining abundances of species subject to significant dissociation. Increased spectral coverage may similarly improve constraints on abundance gradients, but further simulations are required to understand what data are best able to constrain these effects.


\subsection{Considerations for ELTs}

Figure \ref{fig:injtests} demonstrates that at sensitivities achievable by ELTs, phase-dependent changes in spectral features can become obvious. While the simulated case is extreme, the absence of H$_2$O in the second half of the time series compared to the first is so clearly detected that we expect a a more gradual change in the feature strength would also be easily detectable. Future analysis pipelines for ELT observations will need to account for changes in relative feature strength with orbital phase, or risk inferred abundances being biased by the observing geometry. 

Further complications may arise as more species are considered. H$_2$O and OH are not the only species expected to have significant spatial abundance variation in UHJs. Many transition metal species, including Fe, Ti, and Ca have been observed in ionized states on the daysides of the hottest UHJs \citep[e.g.][]{zhang2026, guo2026}, and presumably recombine at the limbs or on the nightsides. Slightly cooler UHJs do not show evidence for ionized species, but for these planets Fe condensation and Ti cold trapping may lead to different spatial abundance patterns \citep[e.g.][]{ehrenreich2020, pelletier2023} Winds may also result in advection of materials from the dayside to the nightside \citep{parmentier2026}. While cooler planets will not have the same dissociation and ionization processes that are seen in UHJs, photochemistry could lead to similar phase-dependent changes in the observed atmospheric spectrum. 

Existing 1D retrieval architectures will struggle to handle these effects. The opacity tables used in these retrievals have large memory footprints, making Doppler shifting each opacity table to match the observed reference frame of each species computationally expensive. Changing feature strengths with orbital phase may require running multiple radiative transfer calculations per log-likelihood call, greatly increasing the computational cost of retrievals. Parameterizing these changes poses a further challenge, as each species could vary differently in both velocity and strength, quickly leading to an infeasible number of free parameters if very flexible parameterizations are used.

Very high SNR observations may allow more direct line fitting approaches which are currently infeasible. Fitting the strength and velocity offset of observed molecular features on a frame-by-frame basis might enable a significant reduction in the size and complexity of the retrieval inputs compared to fitting the full spectrum. In this setup, the forward model would attempt to fit a global circulation pattern that replicates the observed relative strengths and offsets of spectral lines, rather than generating a fit to the spectrum itself. This approach would require a parameterized representation of global circulation patterns that can be rapidly computed for model comparison. 

\subsection{Limitations of eclipsing targets}

The large phase gap between observations due to the secondary eclipse of \ktb\ significantly complicates this analysis. Rather than observing continuously around the substellar point, where dissociation should be strongest, our observations are probing partially overlapping noon-afternoon and morning-noon regions. The requirement to obtain these observations on different nights further complicates interpretation by introducing possible long-term instrument systematics, making it difficult to establish whether apparent differences between epochs, such as the measured inter-epoch velocity offset, are astrophysical or instrumental in nature. 

A non-transiting target would permit continuous observations through the stellar conjunction, eliminating these challenges. HRCCS has a long history of detecting non-transiting targets, including the bright benchmark targets $\tau$ Boo~b \citep[e.g.][]{brogi2012, rodler2012, panwar2024} and 51~Peg~b \citep{birkby2017, cont2026}. While non-transiting planets are generally less well characterized and have less precise ephemerides, HRCCS analyses can make detections even with several hours of accumulated epehemeris error \citep{finnerty2025hd143}, and for ultra-hot Jupiters very wide phase coverage can be obtained in a single night, reducing the risk of non-detection due to ephemeris uncertainties. Non-transiting planets would also permit access to higher latitudes in the case of low-inclination planets, in addition to probing longitude through phase-resolved observations. 

We note that the lack of known non-transiting UHJs is entirely an observational bias. Planets hot enough to be considered UHJs are typically found around hot stars ($\rm T_{eff} \gtrsim6500\ K$), which marks the Kraft break between fast rotating stars at higher temperatures and slower rotating stars at cooler temperatures \citep{kraft1967, wang2026}. The rotational broadening of stellar lines in these hotter host stars poses a significant challenge for radial velocity planet searches, leaving transit photometry as the only current method for detecting UHJs. While the transit probabilities is higher for UHJs than any other exoplanet population, it is still of order $10^{-1}$. The existence of $\sim10$ transiting UHJs around stars with $K<8$ therefore implies the existence of $\sim100$ non-transiting UHJs with host stars of similar brightness. If these planets could be detected, this untapped population could improve 3D characterization techniques and enable novel tests of our understanding of atmospheric circulation in UHJs.

\section{Summary and conclusions}\label{sec:conc}

We presented an analysis of previously published post-eclipse $K$-band observations of \ktb\ obtained with Keck/KPIC, combined with new pre-eclipse observations. Both epochs lead to strong detections of \ktb\ dominated by CO features, with evidence for weak H$_2$O features, consistent with previous analyses of the post-eclipse observations. Similar results are obtained from both chemical equilibrium retrievals and free retrievals using a parameterized model for H$_2$O dissociation. Results are also consistent between analyzing each epoch separately or performing a joint retrieval on both epochs while permitting a separate $P-T$ profile for each epoch. We measure a $-5.4\pm2.5$ \kms\ velocity offset in the planet signal between the two epochs, which could be due to instrument systematics or global circulation patterns.

In addition to the retrieval analysis, present a new method for assessing the evolution of detection strength over a high-resolution time series by comparing observations to models containing only a single molecular opacity source. In UHJs, CO is expected to have a globally constant abundance and provides a stable tracer to compare against more variably distributed species such as H$_2$O. Comparing to CO provides a self-consistent normalization for changes in airmass, observing conditions, and visible fraction of the planetary dayside, separating these effects from actual changes in the planetary spectrum with orbital phase. This analysis does not provide convincing evidence of changes in the H$_2$O features strength with orbital phase in the observations of \ktb, which simulations suggest is a limitation of the signal-to-noise. Simulations at higher SNR, which could be obtained using ELTs, are clearly sensitive to changes in H$_2$O feature strength, suggesting that this analysis will be feasible with future facilities.

\begin{acknowledgments}
L. F. is a member of UM-PRO. This work was supported by a grant from the Heising-Simons Foundation and NASA Exoplanet Research Program Grant \#80NSSC25K7154. This research was supported in part through computational resources and services provided by Advanced Research Computing at the University of Michigan, Ann Arbor.

Funding for KPIC has been provided by the California Institute of Technology, the Jet Propulsion Laboratory, the Heising-Simons Foundation (grants \#2015-129, \#2017-318, \#2019-1312, \#2023-4597, \#2023-4598), the Simons Foundation (through the Caltech Center for Comparative Planetary Evolution), and the NSF under grant AST-1611623. M.C.J. and J.W. were supported in part by NASA Grant 80NSSC23K0692.

The data presented herein were obtained at the W. M. Keck Observatory, which is operated as a scientific partnership among the California Institute of Technology, the University of California and the National Aeronautics and Space Administration. The Observatory was made possible by the generous financial support of the W. M. Keck Foundation. The authors wish to recognize and acknowledge the very significant cultural role and reverence that the summit of Mauna Kea has always had within the indigenous Hawaiian community.  We are most fortunate to have the opportunity to conduct observations from this mountain. 

This research has made use of the NASA Exoplanet Archive and Exoplanet Follow-up Observation Program (ExoFOP; DOI: 10.26134/ExoFOP5) website, which is operated by the California Institute of Technology, under contract with the National Aeronautics and Space Administration under the Exoplanet Exploration Program.

\end{acknowledgments}

\vspace{5mm}
\facilities{Keck:II(NIRSPEC/KPIC)}

\software{astropy \citep{astropy:2013, astropy:2018},  
          \texttt{corner} \citep{corner},
          \petit\ \citep{prt:2019, prt:2020}}

\appendix
\section{Additional Plots}\label{app:corner}

\begin{figure}
    \centering
    \includegraphics[width=0.95\linewidth]{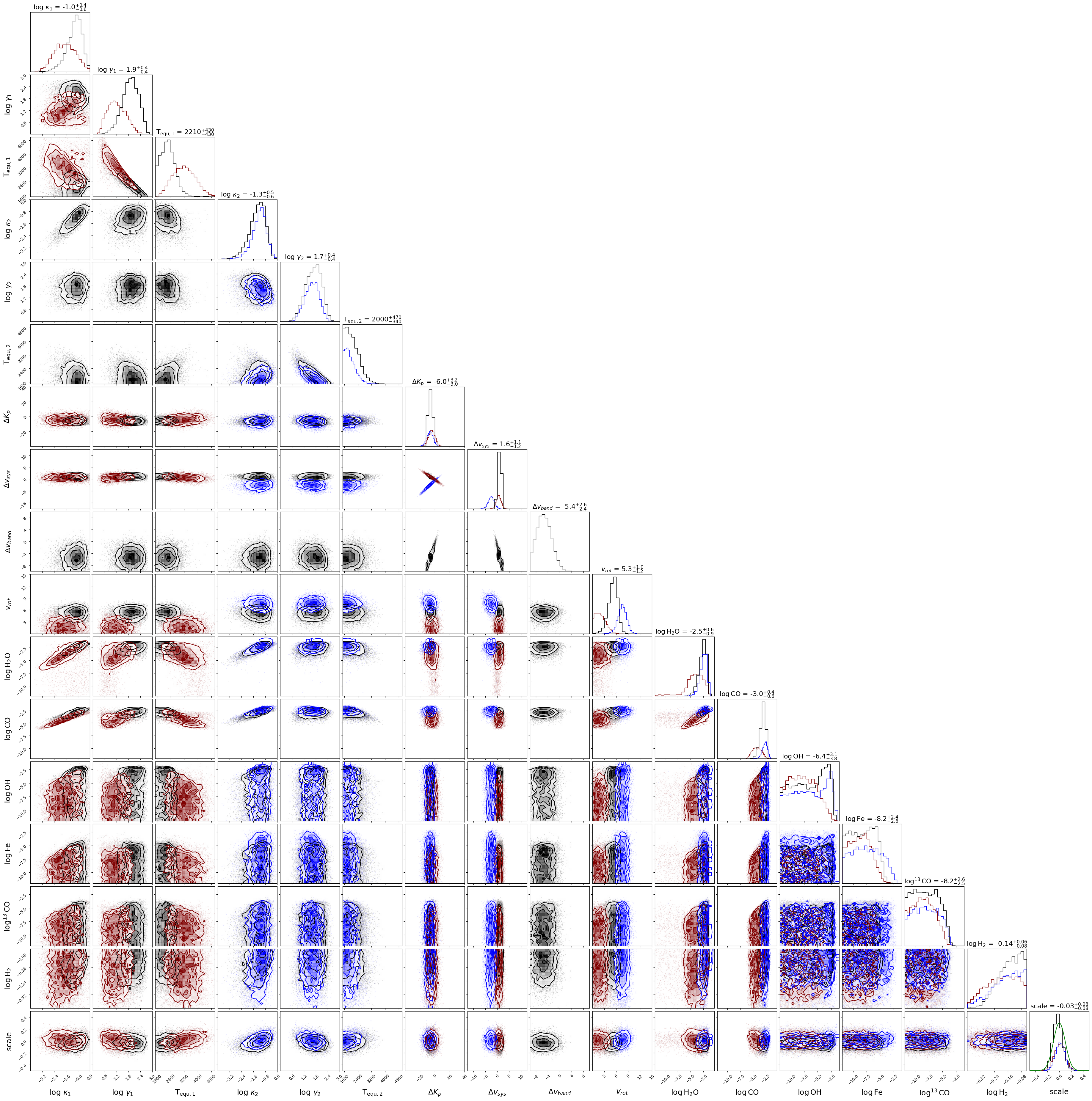}
    \caption{Corner plot from the free retrievals. The joint retrieval is in black, pre-eclipse in maroon, and post-eclipse in blue. The listed values are the medians and $\pm34\%$ confidence intervals from the joint retrieval. }
    \label{fig:freecorner}
\end{figure}

\begin{figure}
    \centering
    \includegraphics[width=0.95\linewidth]{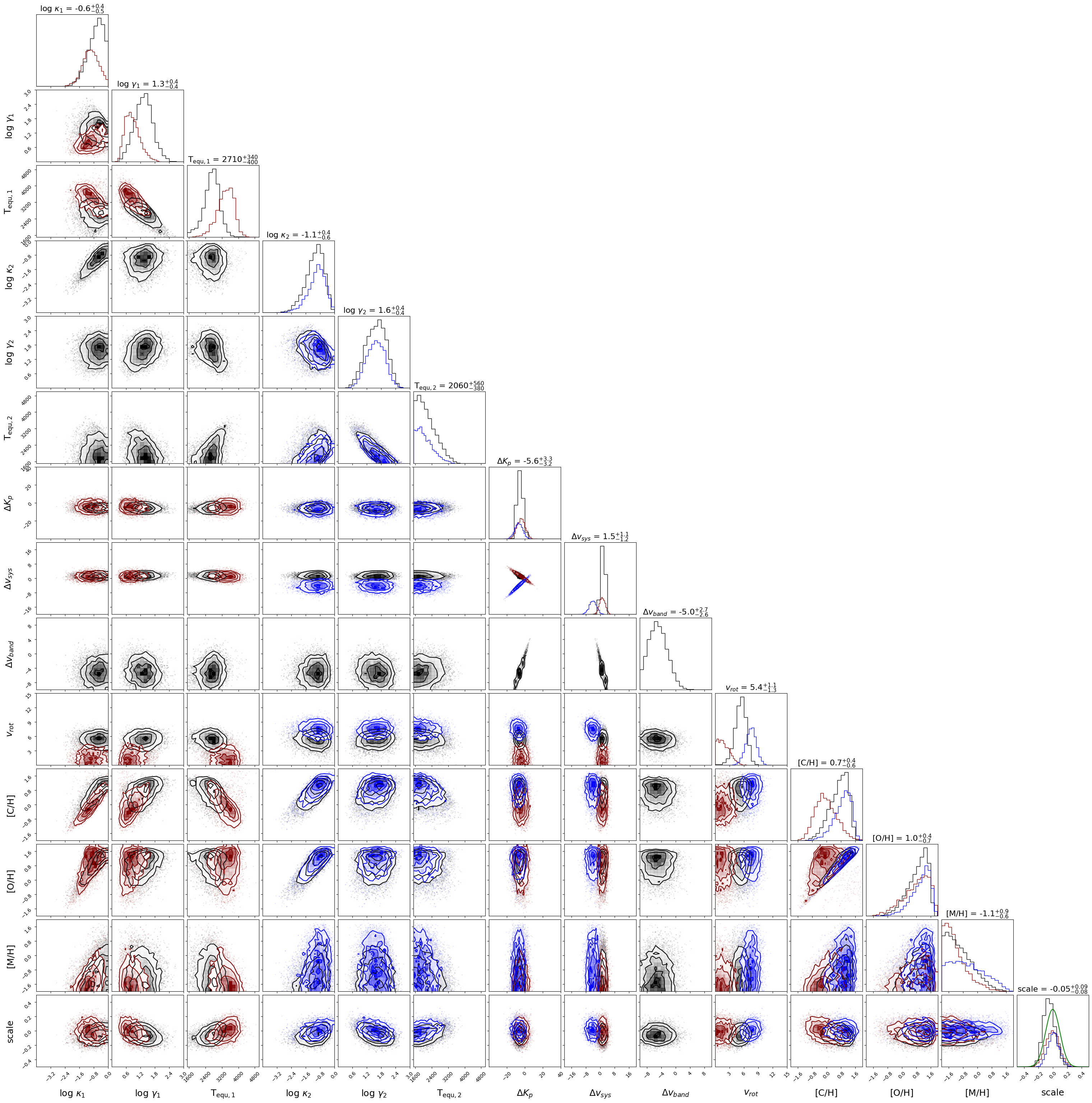}
    \caption{Corner plot from the equilibrium retrievals. The joint retrieval is in black, pre-eclipse in maroon, and post-eclipse in blue. The listed values are the medians and $\pm34\%$ confidence intervals from the joint retrieval.}
    \label{fig:eqcorner}
\end{figure}

\begin{figure}
    \centering
    \includegraphics[width=0.95\linewidth]{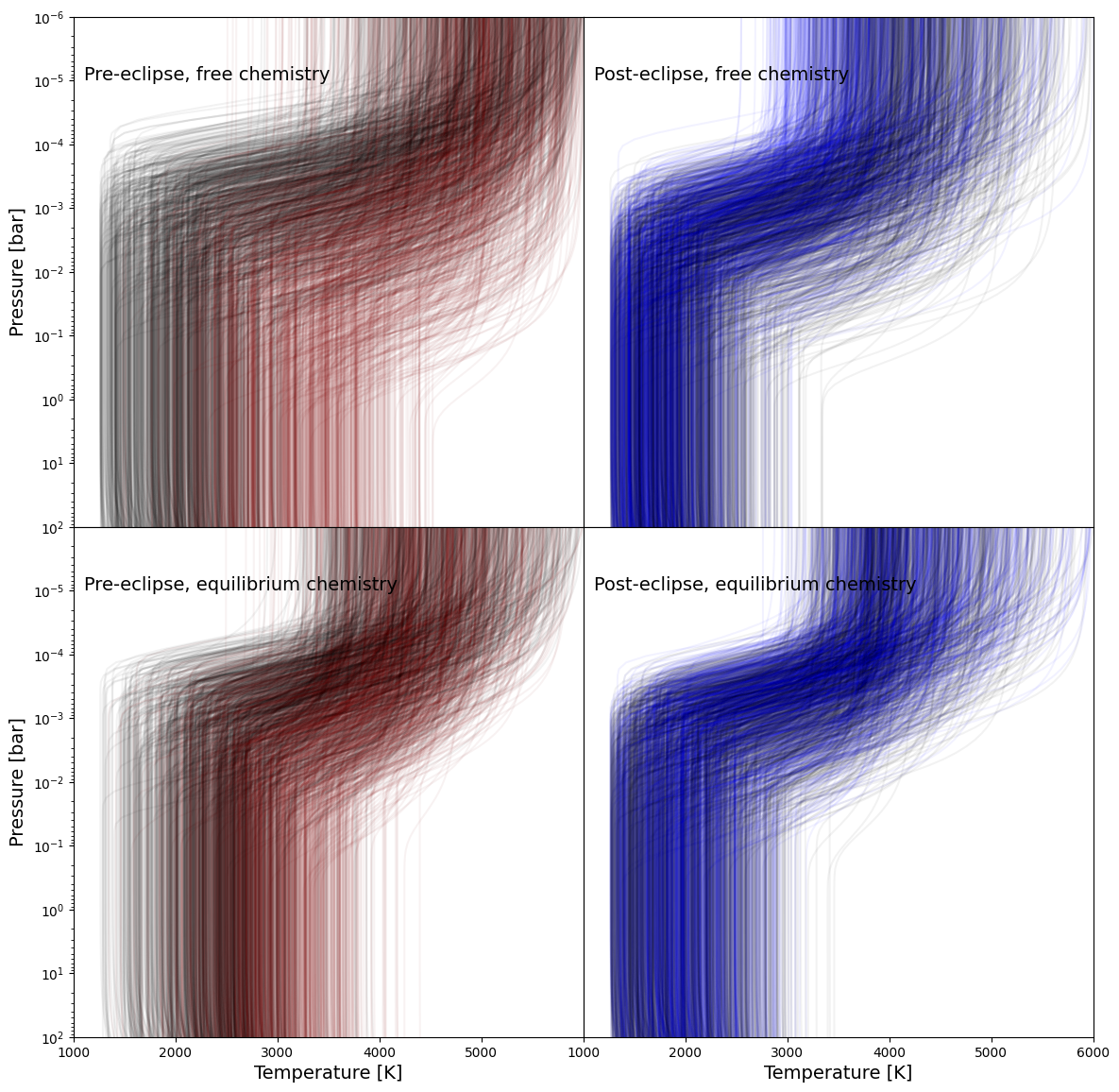}
    \caption{Retrieved $P-T$ profile from the individual epoch retrievals (maroon/blue) and the joint retrievals (black) for the pre-eclipse (left) and post-eclipse (right) epochs. Results from the free chemistry retrieval are on top, and the equilibrium chemistry retrievals in the second row. For each case, we plot 1000 $P-T$ profiles drawn from the retrieved posterior. For the post-eclipse epoch, the joint and individual retrievals show good agreement. For the pre-eclipse epoch, the individual retrieval shows a weak preference for slightly hotter $P-T$ profiles and deeper thermal inversions. This is consistent with the higher continuum and lower abundances preferred by the pre-eclipse retrievals, which results in a similar feature strength relative to the total continuum level.}
    \label{fig:apppt}
\end{figure}

Figure \ref{fig:freecorner} shows the full corner plot from the free retrievals. Figure \ref{fig:eqcorner} shows the full corner plot from the equilibrium retrievals. Figure \ref{fig:apppt} compares the $P-T$ profiles drawn from the retrieved posterior for each phase range, which clarifies the interpretation of differences in the retrieved $P-T$ parameters

\clearpage
\bibliography{exoplanetbib}{}
\bibliographystyle{aasjournalv7}

\end{CJK*}
\end{document}